\documentclass{aa}
\usepackage{graphicx}
\usepackage{txfonts}
\usepackage{mathtools}
\usepackage{bm}
\graphicspath{{figures/}}
\usepackage{hyperref}

\newcounter{stmt}
\newcommand{\stmtenv}[2]{%
  \renewenvironment{#1}[1][]{\par\addvspace{6pt plus 2pt}\noindent
    \refstepcounter{stmt}\textbf{#2~\thestmt}%
    \if\relax\detokenize{##1}\relax\textbf{.}\else\ \textbf{(##1).}\fi\ \itshape\ignorespaces}%
    {\par\addvspace{6pt plus 2pt}}}
\stmtenv{theorem}{Theorem}
\stmtenv{corollary}{Corollary}
\stmtenv{proposition}{Proposition}
\stmtenv{lemma}{Lemma}
\renewenvironment{proof}[1][]{\par\addvspace{3pt}\noindent
  \textit{Proof\if\relax\detokenize{#1}\relax\else\ #1\fi.}\ \ignorespaces}%
  {\hfill$\square$\par\addvspace{6pt plus 2pt}}
\newcommand{\appstatements}{\counterwithin{stmt}{section}}

\newcommand{\vq}{\vec{q}}   \newcommand{\vx}{\vec{x}}   \newcommand{\vy}{\vec{y}}
\newcommand{\vu}{\vec{u}}   \newcommand{\vv}{\vec{v}}   \newcommand{\vw}{\vec{w}}
\newcommand{\vb}{\vec{b}}   \newcommand{\ve}{\vec{e}}   \newcommand{\va}{\vec{a}}
\newcommand{\vp}{\vec{p}}   \newcommand{\vxi}{\vec{\xi}} \newcommand{\vzeta}{\vec{\zeta}}
\newcommand{\vone}{\vec{1}} \newcommand{\vm}{\vec{m}}
\newcommand{\mA}{\tens{A}}  \newcommand{\mB}{\tens{B}}
\newcommand{\mM}{\tens{M}}  \newcommand{\mD}{\tens{D}}  \newcommand{\mJ}{\tens{J}}
\newcommand{\mj}{\tens{j}}  \newcommand{\mI}{\tens{I}}  \newcommand{\mC}{\tens{C}}
\newcommand{\mL}{\tens{L}}  \newcommand{\mK}{\tens{K}}  \newcommand{\mS}{\tens{S}}
\newcommand{\mN}{\tens{N}}  \newcommand{\mX}{\tens{X}}  \newcommand{\mY}{\tens{Y}}
\newcommand{\mP}{\tens{P}}  \newcommand{\mQ}{\tens{Q}}  \newcommand{\mR}{\tens{R}}
\newcommand{\mH}{\tens{H}}  \newcommand{\mLam}{\tens{\Lambda}}
\newcommand{\mW}{\mathcal{W}} \newcommand{\JJ}{\mathbb{J}}
\newcommand{\sZ}{\mathcal{Z}} \newcommand{\sT}{\mathcal{T}}
\newcommand{\sR}{\mathcal{R}} \newcommand{\sV}{\mathcal{V}}
\newcommand{\sK}{\mathcal{K}} \newcommand{\sF}{\mathcal{F}}
\newcommand{\sG}{\mathcal{G}} \newcommand{\vh}{\vec{h}}
\newcommand{\Lc}{\mathcal{L}} \newcommand{\Ec}{\mathcal{E}}
\newcommand{\R}{\mathbb{R}}   \newcommand{\C}{\mathbb{C}}
\newcommand{\T}{^{\mathsf{T}}}
\newcommand{\dd}{\mathrm{d}}  \newcommand{\ii}{\mathrm{i}} \newcommand{\ee}{\mathrm{e}}
\newcommand{\Disc}{\operatorname{Disc}} \newcommand{\diag}{\operatorname{diag}}
\newcommand{\Hess}{\operatorname{Hess}} \newcommand{\ind}{\operatorname{ind}}
\newcommand{\tr}{\operatorname{tr}}     \newcommand{\sgn}{\operatorname{sgn}}
\newcommand{\psis}{\psi_{*}}
\newcommand{\mh}{\hat{m}}

\begin{document}
\title{Linear stability of triangular relative equilibria under arbitrary central forces}
\titlerunning{Stability of triangular three-body equilibria}
\author{John A. Arredondo\inst{1} \and Alejandro C\'ardenas-Avenda\~no\inst{2}}
\authorrunning{J. A. Arredondo and A. C\'ardenas-Avenda\~no}
\institute{Facultad de Matem\'aticas e Ingenier\'ia, Fundaci\'on Universitaria Konrad Lorenz, Bogot\'a, Colombia
\and Department of Physics, Wake Forest University, Winston-Salem, NC, USA}
\date{}
\abstract
{Three bodies can orbit at the corners of a rigidly rotating triangle, as the Trojan asteroids and co-orbital satellites approximately do. Under Newtonian gravity the triangle is equilateral and linearly stable only if one mass greatly exceeds the other two (Gascheau--Routh condition). Radiation pressure, oblateness, and other physical effects alter each pair force differently, changing the triangle's shape and stability.}
{We determine which properties of three arbitrary central pair forces decide the linear stability of the triangle.}
{We linearized the planar equations of motion of three finite masses and reduced the three internal motions to a closed-form cubic in the squared growth rate. Besides the mass fractions and the angles, its coefficients contain one number per side, the \emph{stiffness}, which measures how steeply the force between the two bodies falls off with separation.}
{The triangle is linearly stable when four inequalities in these quantities hold strictly, and exponentially unstable when any is violated. A massless particle with two distinct nonzero oscillation frequencies stays linearly stable when given a sufficiently small mass, provided the other two bodies form a stable pair whose radial oscillation shares neither frequency. When it shares one, and both forces on the particle have positive stiffness, the small mass destabilizes the triangle at the lower frequency but not at the higher one.}
{Our results provide a procedure to test the stability of a rotating triangle under any central pair forces from its masses, its sides, and its pair laws. We apply it to radiation pressure, oblate bodies, and the Manev, Schwarzschild-type, and Lennard-Jones laws. For Saturn's co-orbital satellites and for the Sun, Jupiter, and a Trojan asteroid, oblateness shifts the critical mass fraction by less than one percent, so the classical condition remains adequate.}
\keywords{celestial mechanics -- planets and satellites: dynamical evolution and stability -- gravitation -- instabilities -- methods: analytical -- methods: numerical}
\maketitle
\nolinenumbers
\section{Introduction}\label{sec:intro}

Three bodies of arbitrary masses can move under Newtonian gravity so that they stay at the vertices of an equilateral triangle, which rotates rigidly about their center of mass. The Solar System realizes this solution approximately: Trojan asteroids accompany Jupiter, Mars, and Neptune near the triangular points of their orbits, and so do small companions of the Saturnian satellites Tethys and Dione \citep{Emery15}. Whether such a triangle survives a small displacement depends on how the mass is shared among the three bodies. Once the drift of the center of mass and the rotation of the triangle as a whole are set aside, the linearized motion stays bounded if and only if
\begin{equation}\label{eq:routh}
 f=\frac{m_1m_2+m_1m_3+m_2m_3}{\mu^2}<\frac1{27}
\end{equation}
\citep{Gascheau,Routh}, where $\mu=m_1+m_2+m_3$ is the total mass. The \emph{mass parameter} $f$ vanishes when one body holds all the mass and reaches its largest value, $1/3$, for three equal masses, so that Eq.~(\ref{eq:routh}) requires one body to be much more massive than the other two. In the limit of a massless third body, for instance, the less massive of the other two bodies, called the \emph{primaries}, must hold less than a fraction $(1-\sqrt{23/27})/2\simeq0.03852$ of their combined mass for linear stability. At the exact threshold, two oscillation frequencies coincide, and some perturbations grow linearly in time.

Equation~(\ref{eq:routh}) is a statement about one force law, the inverse square, acting between every pair. Other interactions can, however, act between the bodies. To pose the problem for them, we describe the interaction of bodies $i$ and $j$ by a \emph{force function} $g_{ij}(r)$ of their separation $r$, such that their potential energy is $-m_im_j\,g_{ij}(r)$ and their mutual attraction has a magnitude $m_im_jF_{ij}(r)$, with $F_{ij}=-g_{ij}'$. In units in which the gravitational constant is one, Newtonian gravity is $g_{ij}=1/r$ and $F_{ij}=1/r^2$. Two properties of each law matter, both evaluated at the separation $r_{ij}$ of the pair in the triangle. The first is the strength of the force. A triangle rotates rigidly at the rate $\omega$ if and only if the three pairs exert the same force per unit separation,
\begin{equation}\label{eq:introcc}
 \frac{F_{12}(r_{12})}{r_{12}}=\frac{F_{13}(r_{13})}{r_{13}}=\frac{F_{23}(r_{23})}{r_{23}}=\frac{\omega^2}{\mu}. 
\end{equation}
Three identical laws are thus satisfied by three equal sides, whereas three different laws, in general, require an isosceles or a scalene triangle. The second property is the rate at which the force changes with the separation, which governs the response of the triangle to a displacement. This rate can be measured by the dimensionless \emph{stiffness},
\begin{equation}\label{eq:introkappa}
 \kappa_{ij}=1-\frac{\dd\ln F_{ij}}{\dd\ln r}\bigg|_{r=r_{ij}},
\end{equation}
which is the negative logarithmic slope of the force per unit separation, $F_{ij}/r$. A force function proportional to $r^{-a}$, whose force is proportional to $r^{-a-1}$, has $\kappa=a+2$ at every separation, so that Newtonian gravity ($a=1$) has $\kappa=3$ on each side. A stiffness above 3 belongs to a force that falls off faster than the inverse square, and a negative stiffness indicates a force per unit separation that grows with distance.

\begin{table}
\caption{Pair interactions considered in this work. For each we give the force function $g(r)$ in units in which the gravitational constant is one, the values taken by the stiffness $\kappa$ of Eq.~(\ref{eq:introkappa}) at the separations where the pair attracts, and the section in which it is treated. The constants $\alpha_{ij}$, $\beta$, and $C_i$ are positive, $a\alpha>0$, and $b=2$ or 3 in the repulsive case. The ranges of $\kappa$ follow from Eq.~(\ref{eq:kappa}).}
\label{tab:laws}
\centering
\begin{tabular}{@{}llll@{}}
\hline\hline
Interaction & $g(r)$ & $\kappa$ & Sect.\\
\hline
Newtonian gravity & $r^{-1}$ & 3 & \ref{sec:linear}\\
Power law & $\alpha\,r^{-a}$ & $a+2$ & \ref{sec:equal}\\
Radiation pressure & $\alpha_{ij}\,r^{-1}$ & 3 & \ref{sec:pairG}\\
Oblate bodies & $r^{-1}+(C_i+C_j)\,r^{-3}$ & 3 to 5 & \ref{sec:oblate}\\
Manev & $r^{-1}+\beta\,r^{-2}$ & 3 to 4 & \ref{sec:uniform}, \ref{sec:manev}\\
Schwarzschild type & $r^{-1}+\beta\,r^{-3}$ & 3 to 5 & \ref{sec:uniform}\\
Repulsive term & $r^{-1}-\beta\,r^{-b}$ & below 3 & \ref{sec:nonmonotone}\\
Lennard-Jones & $2r^{-6}-r^{-12}$ & below 8 & \ref{sec:nonmonotone}, \ref{app:lj}\\
\hline
\end{tabular}
\end{table}

Several familiar interactions differ from Newtonian gravity in one or both of these properties (Table~\ref{tab:laws}). Radiation pressure on a small particle reduces the attraction of each luminous primary by a constant factor. Each force keeps its inverse-square form, and hence its stiffness of 3, but the two attractions on the particle are rescaled by different amounts, which changes the angles of the triangle \citep{Chernikov70,Schuerman80}. The quadrupole of an oblate body, such as a rotating planet or star, adds to its attraction a term that decays as $r^{-4}$, which changes the angles as well and raises the stiffness above 3 \citep{Subbarao75,Arredondo12}. The theory of the Lagrangian satellites of Tethys and Dione, for instance, includes the oblateness of Saturn \citep{Oberti03}. Terms of the same form serve as classical models of relativistic corrections \citep[][p.~14423]{Schmah06}: a term in $r^{-2}$ in the potential of Manev \citep{Maneff,Diacu}, and a term in $r^{-3}$ in potentials of Schwarzschild type \citep{AP}. For molecules, finally, the Lennard-Jones potential combines a short-range repulsion with an attraction at larger distances \citep{Jones,CLP}, and its stiffness can take either sign. In none of these cases do the three pairs need to obey the same law since the laws differ as soon as the bodies differ in luminosity, oblateness, or, for the potential of Manev, in mass. This leads to the question addressed in this paper: \textit{When the three pairs obey different force laws, what determines whether a perturbation of the resulting triangle stays bounded?}

This question has so far been answered only in special cases. For an equilateral triangle under a force law common to the three pairs, a change of size at fixed shape decouples from the two motions that change the shape. For a power law, this gives the two stability conditions found by \citet{Routh}. \citet{Santoprete} used the same decoupling to derive an inequality that depends on the size of the triangle for a sum of two attractive powers. For an arbitrary common law, \citet{Santos27} expressed the criterion for the spectral stability of the equilateral triangle through the negative logarithmic slope of the force, which is $\kappa-1$ in the notation of Eq.~(\ref{eq:introkappa}).

Triangles that are not equilateral have mostly been treated in restricted problems in which the third body is a particle that exerts no force on the two primaries. The works on radiation pressure and on oblate primaries cited above are of this kind, and each provides the stability condition of the massless particle for its own force law. When all three masses are finite, perturbing the triangle also perturbs the orbit of the primaries, and explicit conditions are rarer. They are known for inverse-square forces with a different constant for each pair, as in charged triangles \citep{AlfaroPC,ZhouLong}, and for the first post-Newtonian triangle \citep{Yamada15,Yamada17}, whose equations of motion are not a sum of central pair forces.

The general problem was formulated by \citet{Schmah06}, who allowed a distinct potential for each of the three pairs. They reduced the spectral stability of any planar triangular equilibrium to the determinant of a $3\times3$ matrix pencil, which they evaluated in closed form for the Newtonian equilateral triangle and numerically for isosceles molecules. In their concluding remarks \citep[][p.~14423]{Schmah06}, they noted that the corrections due to radiation pressure and oblateness had been studied mainly in the two-body and restricted three-body problems, and that the existence and stability of non-equilateral triangles of three spinning spheroids were then open. For a spheroid and two point masses, \citet{Hernandez15} evaluated the same determinant for isosceles and scalene triangles. They obtained a cubic in the squared eigenvalue, computed its coefficients numerically, and tested its roots through the sign of its discriminant and its coefficients. How this cubic depends on the masses, on the shape of the triangle, and on the three force laws has remained implicit.

In this work, we derived the coefficients of this cubic in closed form for three independently specified smooth central forces. We applied the same test to its roots as \citet{Hernandez15} and obtained the explicit dependence of the coefficients on the mass fractions, the angles of the triangle, and the three stiffnesses of Eq.~(\ref{eq:introkappa}). The resulting four inequalities apply to any assignment of the interactions of Table~\ref{tab:laws} to the three sides and reduce, for Newtonian gravity, to the spectral bound $27f\le1$.

These inequalities decide whether a perturbation grows exponentially, and the cubic also tells us what happens at their boundary. Its three roots give the frequencies of the three internal motions, those that change the side lengths. When two of these \emph{internal frequencies} coincide, or one of them vanishes, some perturbations can still grow as a power of time. Two frequencies coincide, in particular, in the limit of a massless third body when the binary formed by the primaries oscillates radially at the frequency of one of the two oscillations of the particle. We found that, with all other parameters fixed, a sufficiently small third mass then destabilizes the triangle at the lower of these two frequencies and not at the higher one, if both forces on the particle have positive stiffness. A frequency vanishes, for nonzero stiffnesses, exactly where the angular momentum is stationary as a function of the rotation rate along a family with fixed masses and force laws, and under the same assumption the signs of the stiffnesses tell us whether a linearly stable triangle minimizes the energy at fixed angular momentum or owes its stability to the Coriolis force at an energy saddle. Finally, we applied the criterion to the interactions of Table~\ref{tab:laws}, to show how each of them displaces the classical stability boundary.

Throughout, we consider planar perturbations of a circular motion under conservative central forces. Dissipative forces are discussed in Sect.~\ref{sec:energy}, and vertical displacements, which leave the planar criteria unchanged for central pair laws, in Appendix~\ref{app:prolate}.

The remainder of the paper is organized as follows. Section~\ref{sec:model} derives Eq.~(\ref{eq:introcc}), with the notation of Fig.~\ref{fig:notation}, and shows that masses, angles, and stiffnesses can be prescribed independently. Section~\ref{sec:criterion} gives the cubic and the stability criterion. We show how the cubic factors when the three stiffnesses are equal or the third mass vanishes, and how a small third mass splits a double root at resonance. In Sect.~\ref{sec:energy}, we relate the constant coefficient to the angular momentum and to the index of the reduced energy. Section~\ref{sec:applications} applies these results to the interactions of Table~\ref{tab:laws}: radiation pressure, oblate bodies (Fig.~\ref{fig:oblate}), two-term laws of Manev and Schwarzschild type (Fig.~\ref{fig:fc}), and laws with a repulsive term. We discuss the scope of the results in Sect.~\ref{sec:discussion}. The proofs are in Appendices~\ref{app:cubic}--\ref{app:krein}, and Appendices~\ref{app:closed}--\ref{app:prolate} collect closed forms, the Lennard-Jones example (Fig.~\ref{fig:lj}), the Manev law with mass-dependent coefficients (Fig.~\ref{fig:manev}), and the case of a prolate body.

\section{Rotating triangles under general pair forces}\label{sec:model}

\begin{figure}
\centering
\includegraphics[width=0.75\hsize]{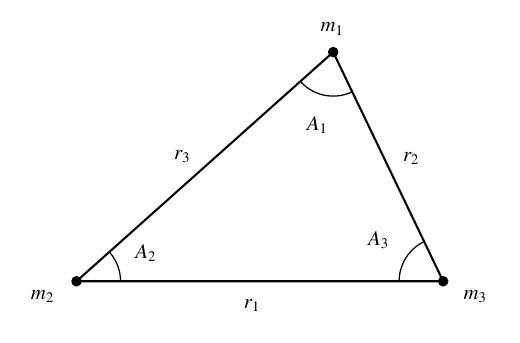}
\caption{Notation for a noncollinear triangle. The masses $m_1$, $m_2$, and $m_3$ run counterclockwise around its vertices. The side of length $r_k$ lies opposite body $k$ and joins the other two bodies, and $A_k$ is the interior angle at body $k$. The side $r_1$, for example, is the separation of bodies 2 and 3, whose mutual force function in Eq.~(\ref{eq:U}) is $g_1=g_{23}$.}
\label{fig:notation}
\end{figure}

We consider three point masses $m_1,m_2,m_3>0$ that move in a plane, with positions $\vq=(\vq_1,\vq_2,\vq_3)\in\R^6$ and total mass $\mu=m_1+m_2+m_3$. Each pair interacts through a central force, so the equations of motion are $\mM\ddot\vq=\nabla U(\vq)$. Here $\mM$ is diagonal with entries $m_1,m_1,m_2,m_2,m_3,m_3$, and the force function is
\begin{equation}\label{eq:U}
U(\vq)=\sum_{i<j}m_im_j\,g_{ij}(r_{ij}),\qquad r_{ij}=|\vq_i-\vq_j|,
\end{equation}
with potential energy $-U$. As in Sect.~\ref{sec:intro}, $g_{ij}$ is the force function of the pair $\{i,j\}$ (Table~\ref{tab:laws}). The only requirement on the pair laws is that each $g_{ij}$ be smooth for $r_{ij}>0$. In particular, the laws may differ between pairs and may depend on the masses. Since each law belongs to one side of the triangle, it is convenient to label every side by the opposite body, as in Fig.~\ref{fig:notation}. For $\{i,j,k\}=\{1,2,3\}$, we thus write $g_k=g_{ij}$, $r_k=r_{ij}$, and $\mu_k=\mu-m_k$ for the pair law, the separation, and the combined mass of the pair of bodies $i$ and $j$. The angle opposite $r_k$ is $A_k$, and we take indices modulo 3.

The motions of interest are those in which the three side lengths stay fixed. In such a \emph{relative equilibrium} the triangle rotates rigidly about its center of mass at a constant rate $\omega>0$, with $\vq(t)=\ee^{-\omega\mJ t}\vx_*$. Here a subscript on the identity matrix $\mI$ gives its size, which we omit when it is clear, and the Kronecker product $\mJ=\mI_3\otimes\mj$ applies $\mj=\bigl(\begin{smallmatrix}0&1\\-1&0\end{smallmatrix}\bigr)$ to the two coordinates of each body. Thus $\ee^{-\omega\mJ t}$ turns all three bodies counterclockwise by the angle $\omega t$. In the frame that rotates with the triangle, $\vq=\ee^{-\omega\mJ t}\vx$, a relative equilibrium is a point at rest. The conjugate momenta are $\vy=\mM(\dot\vx-\omega\mJ\vx)$, and the Hamiltonian is $H=\tfrac12\vy\T\mM^{-1}\vy+\omega\,\vy\T\mJ\vx-U(\vx)$. Rigid rotation corresponds to a fixed point with $\vy_*=-\omega\mM\mJ\vx_*$. Such a point exists at $\vx_*$ if and only if
\begin{equation}\label{eq:RE}
\nabla U(\vx_*)=-\omega^2\,\mM\vx_* .
\end{equation}
Adding the three blocks of Eq.~(\ref{eq:RE}) shows that the center of mass of $\vx_*$ is at the origin. We treat only noncollinear $\vx_*$.

For a noncollinear triangle, Eq.~(\ref{eq:RE}) can be tested one side at a time, as in the conditions of \citet[][Eq.~3.12]{Schmah06} for distinct pair potentials. To see this, let $\psi_k(r)=-g_k'(r)/r$, and $\psi_{ij}=\psi_k$ for the pair $\{i,j\}$. The force on body $i$ is $\nabla_{\vq_i}U=-\sum_{j\ne i}m_im_j\,\psi_{ij}(r_{ij})\,(\vq_i-\vq_j)$, so that pair $k$ attracts at the distance $r$ if and only if $\psi_k(r)>0$. A noncollinear configuration with its center of mass at the origin is then a relative equilibrium with the rate $\omega$ if and only if
\begin{equation}\label{eq:cc}
\psi_1(r_1)=\psi_2(r_2)=\psi_3(r_3)=\psis\equiv\frac{\omega^2}{\mu}>0 .
\end{equation}
Indeed, the center-of-mass identity $\mu\vx_i=\sum_jm_j(\vx_i-\vx_j)$ puts the block for body $i$ in Eq.~(\ref{eq:RE}) in the form $\sum_{j\ne i}m_j\,[\psi_{ij}(r_{ij})-\psis]\,(\vx_i-\vx_j)=0$. Since the two side vectors that meet at body $i$ are independent and both masses are positive, the sum vanishes exactly when both brackets vanish.

Since $\psi_k=F_k/r$ is the force of pair $k$ per unit separation and per unit $m_im_j$, Eq.~(\ref{eq:cc}) is Eq.~(\ref{eq:introcc}), and the common force per unit separation fixes the rotation rate. At a given rate, each admissible length $r_k$ is therefore a root of $\psi_k(r)=\omega^2/\mu$, and the masses enter this condition only through their sum and through any explicit mass dependence of the laws. If the three laws coincide, $g_k=g$, the equilateral triangle of any side $d$ with $\psi(d)>0$ is a relative equilibrium for all masses, and every triangular relative equilibrium is equilateral if $\psi$ is injective. By contrast, pair-dependent laws can give isosceles or scalene triangles. For example, $g_k=\alpha_kr^{-a}$ with $a\ne-2$ and $a\alpha_k>0$ gives $r_k=(a\alpha_k/\psis)^{1/(a+2)}$. The sides are then proportional to $(a\alpha_k)^{1/(a+2)}$, and the equilibrium exists when these three lengths satisfy the strict triangle inequalities.

Equation~(\ref{eq:cc}) fixes the value of $\psi_k$ on each side, but not how that value changes when the side is stretched. The response of the triangle to a displacement depends on this slope as well. Since $\psi_k(r_k)=\psis>0$, we can express the slope through the dimensionless \emph{stiffness},
\begin{equation}\label{eq:kappa}
\kappa_k=-\frac{r\,\psi_k'(r)}{\psi_k(r)}\bigg|_{r=r_k}=1+\frac{g_k''(r_k)}{\psis}.
\end{equation}
With $F_k=r\psi_k$, this is the definition of Eq.~(\ref{eq:introkappa}), $\kappa_k=1-\dd\ln F_k/\dd\ln r$, so that a force proportional to $r^{-a-1}$ has $\kappa=a+2$: 3 for Newtonian gravity, 0 for a linear spring, and 1 for a constant force.

A single power thus fixes the stiffness, whatever the size of the triangle. With two powers, $g_k=\alpha_kr^{-a}+\beta_kr^{-b}$, $a\ne b$, and $ab\ne0$, as in the last five rows of Table~\ref{tab:laws}, the stiffness depends on the separation, and Eq.~(\ref{eq:kappa}) gives
\begin{equation}\label{eq:kappatheta}
\begin{aligned}
\kappa_k&=(a+2)\,\theta_k+(b+2)\,(1-\theta_k),\\
\theta_k&=a\,\alpha_k\,r_k^{-a-2}/\psis,
\end{aligned}
\end{equation}
where $\theta_k$ is the signed share of the first term in $\psi_k(r_k)$. It lies in $[0,1]$ if and only if neither term repels. Conversely, every real $\kappa_k$ corresponds to one $\theta_k$, and the constants $\alpha_k=\theta_k\psis r_k^{a+2}/a$ and $\beta_k=(1-\theta_k)\psis r_k^{b+2}/b$ satisfy Eq.~(\ref{eq:cc}). Any noncollinear triangle with any masses and any prescribed stiffnesses is therefore a relative equilibrium of suitable two-term laws. In what follows, we treat the masses, the angles, and the stiffnesses as independent parameters.

\section{Stability criterion}\label{sec:criterion}

To determine how the triangle responds to a displacement, we look for perturbations of the fixed point of Sect.~\ref{sec:model} that are proportional to $\ee^{\lambda t}$ in the rotating frame. A real positive $\lambda$ is a growth rate, and an imaginary $\lambda=\ii\omega\,\Omega$ is an oscillation at $\Omega$ times the rotation rate. The amplitudes satisfy $\mL(\nu)\,\delta\vx=0$, where
\begin{equation}\label{eq:L}
\mL(\nu)=\mC+(1-\nu^2)\,\mI+2\nu\,\mJ,\qquad\nu=\lambda/\omega,
\end{equation}
$\mC=\omega^{-2}\mM^{-1}\Hess U(\vx_*)$, and $\Hess U$ is the matrix of second derivatives of $U$. The matrix $\mC$ contains the pair forces, the term $(1-\nu^2)\,\mI$ the centrifugal force and the acceleration, and $2\nu\,\mJ$ the Coriolis force. A value of $\lambda$ is thus admissible when $\det\mL$ vanishes, and \citet[][Eqs.~13--16]{Santoprete} calls this determinant the \emph{stability polynomial} $G(z)$ in $z=\nu^2$. The characteristic polynomial of the linearized equations, $\omega^{12}\det\mL(\lambda/\omega)$, has degree twelve, since each of the six coordinates obeys an equation of second order. The equilibrium is \emph{spectrally stable} when all twelve eigenvalues $\lambda$ lie on the imaginary axis, so that no linear perturbation grows exponentially.

This determinant can be evaluated in closed form, and it involves the pair laws only through the stiffnesses $\kappa_k$ of Eq.~(\ref{eq:kappa}). The masses, the angles, and the stiffnesses enter through a few combinations: a mean $\bar\kappa$ of the stiffnesses, in which each side is weighted by the combined mass $\mu_k$ of its pair, weights $\sigma_k$ that carry the angles, and sums of products of two and of three stiffnesses, each labeled by its weights,
\begin{align}
\bar\kappa&=\frac1{2\mu}\sum_k\mu_k\kappa_k,\qquad E_m=\frac1\mu\sum_km_k\,\kappa_{k+1}\kappa_{k+2},\label{eq:kbar}\\
\sigma_k&=m_{k+1}m_{k+2}\sin^2A_k,\qquad W=\sigma_1+\sigma_2+\sigma_3,\label{eq:sigma}\\
E_\sigma&=\frac1{\mu^2}\sum_k\sigma_k\,\kappa_{k+1}\kappa_{k+2},\qquad E_W=\frac{W}{\mu^2}\,\kappa_1\kappa_2\kappa_3.\label{eq:Eb}
\end{align}
The sum $W$ of the geometric weights vanishes for a collinear configuration and equals $\tfrac34\mu^2f$ on the equilateral triangle, where $f$ is the mass parameter of Eq.~(\ref{eq:routh}). Theorem~\ref{thm:main} states that six of the twelve eigenvalues are the same for every triangle and every choice of pair laws, and that the other six are given by the roots of a cubic in $z$.

\begin{theorem}[the cubic]\label{thm:main}
Let $\vx_*$ be a noncollinear relative equilibrium of the force function in Eq.~(\ref{eq:U}), with stiffnesses $\kappa_k$ of any sign or zero. Then the determinant is a polynomial in $z=\nu^2$,
\begin{gather}
\det\mL(\nu)=G(z)=z\,(z+1)^2\,P_3(z),\label{eq:G}\\
P_3(z)=z^3+c_2z^2+c_1z+c_0,\nonumber\\
c_2=8-2\bar\kappa,\quad c_1=16-8\bar\kappa+E_m+E_\sigma,\quad c_0=4E_\sigma-E_W.\label{eq:c0}
\end{gather}
With algebraic multiplicity, the twelve eigenvalues are $0$, $0$, $\pm\ii\omega$, $\pm\ii\omega$, and $\pm\omega\sqrt{z_s}$ for the three roots $z_s$ of $P_3$. Zero is exactly double if and only if $c_0\ne0$, and $\pm\ii\omega$ are exactly double if and only if $P_3(-1)\ne0$. When $\kappa_1=\kappa_2=\kappa_3=3$, as in Newtonian gravity, $P_3(-1)=0$ and $\pm\ii\omega$ are triple.
\end{theorem}

The proof is in Appendix~\ref{app:cubic}. Its idea is that each pair force depends on one side length, so that each pair responds only to the component of a displacement along its own side. In its relative coordinate, pair $k$ contributes $m_im_j\psi_k(r_k)\,(\kappa_k\vu_k\vu_k\T-\mI)$ to $\Hess U$, with $\vu_k$ the unit vector along the side (Lemma~\ref{lem:hessian}), and Eq.~(\ref{eq:cc}) makes the three $\psi_k(r_k)$ equal. Hence $\mC+\mI$ acts as the identity on translations, which change no side length, and this gives the factor $(z+1)^2$. On the four-dimensional space of displacements that keep the center of mass fixed, it reduces to three rank-one terms, one for each side, weighted by $\kappa_k$. By $\det(\mI+\mA\mB)=\det(\mI+\mB\mA)$, the $4\times4$ determinant then reduces to a $3\times3$ determinant in the sines and cosines of the angles, which expands to $z\,P_3(z)$.

The factor $(z+1)^2$ thus belongs to the motion of the center of mass, and the other factors of $G$ have an equally direct meaning. A center of mass with a constant inertial velocity drifts away, which appears in the rotating frame as an oscillation of linearly growing amplitude at the imaginary eigenvalues $\pm\ii\omega$, that is, as a Jordan block of size two. The factor $z$ belongs to an infinitesimal rotation $\delta\vx=\mJ\vx_*$ of the triangle as a whole. If all $\kappa_k\ne0$ and $c_0\ne0$, its Jordan block has size two as well, because a neighboring triangle of the same family rotates at a slightly different rate and its phase drifts linearly. Neither drift changes the shape of the triangle. The cubic $P_3$ describes what remains, the changes in the three side lengths. A root $z_s<0$ gives an oscillation of frequency $\omega\,\Omega_s$, where $\Omega_s=\sqrt{-z_s}$, whereas a positive or a nonreal root gives growth.

\subsection{Spectral and linear stability}\label{sec:linear}

The two drifts just described are unbounded, yet they say nothing about the stability of the triangle itself, since they displace or turn it as a whole. To exclude them, we follow the Newtonian reduction of \citet[][p.~42]{Moeckel94}. The equilibrium is \emph{linearly stable} if every linearized solution with the center of mass at the origin, zero total momentum, and unchanged angular momentum stays bounded up to rotation. The system that these restrictions leave is Hamiltonian, with three degrees of freedom and the characteristic polynomial $\omega^6P_3(\lambda^2/\omega^2)$ (Appendix~\ref{app:linear}). Linear stability is stronger than spectral stability since eigenvalues that coincide on the imaginary axis can still carry motions that grow as a power of time. Stronger still, the equilibrium is \emph{strongly stable} if every constant Hamiltonian matrix sufficiently close to the reduced matrix generates only bounded solutions \citep[][p.~104]{MeyerOffin17}.

Theorem~\ref{thm:criterion} characterizes spectral stability by four non-strict inequalities on the cubic. If at most one stiffness vanishes, linear and strong stability are equivalent, and each holds exactly when all four inequalities are strict.

\begin{theorem}[stability criterion]\label{thm:criterion}
In the setting of Theorem~\ref{thm:main}, the discriminant of the cubic is
\begin{equation}\label{eq:disc}
\Disc(P_3)=c_2^2c_1^2-4c_1^3-4c_2^3c_0-27c_0^2+18\,c_2c_1c_0 .
\end{equation}

(i) The relative equilibrium is spectrally stable if and only if
\begin{equation}\label{eq:criterion}
\Disc(P_3)\ge0,\qquad c_2\ge0,\quad c_1\ge0,\quad c_0\ge0 .
\end{equation}

(ii) Suppose at most one stiffness $\kappa_k$ vanishes. The equilibrium is linearly stable if and only if all four inequalities of Eq.~(\ref{eq:criterion}) are strict. It is then strongly stable. If Eq.~(\ref{eq:criterion}) holds with at least one equality, the equilibrium is spectrally stable and linearly unstable. In the reduced linearization, a double or triple root $z_0<0$ of $P_3$ gives each eigenvalue $\pm\ii\omega\sqrt{-z_0}$ a single Jordan block of size two or three, respectively. A root $z=0$ of $P_3$ gives zero a single Jordan block, whose size is twice the multiplicity of the root in the reduction and two more in the full linearization.
\end{theorem}

\begin{proof}
(i) By Theorem~\ref{thm:main}, each root $z$ of $G$ gives $\lambda=\pm\omega\sqrt z$, imaginary for $z\le0$. A positive root gives a real pair and exponential growth without oscillation. A nonreal conjugate pair gives eigenvalues off both axes and oscillations of exponentially growing amplitude. The equilibrium is therefore spectrally stable exactly when all roots of $P_3$ are real and nonpositive. The discriminant $\Disc(P_3)=\prod_{s<s'}(z_s-z_{s'})^2$ is negative exactly for a nonreal pair. For nonpositive roots, $c_2=-\sum_sz_s$, $c_1=\sum_{s<s'}z_sz_{s'}$, and $c_0=-z_1z_2z_3$ are nonnegative. Conversely, nonnegative coefficients give $P_3(z)\ge z^3>0$ for $z>0$. Appendix~\ref{app:linear} proves part (ii).
\end{proof}

Part (ii) leaves out the triangles with two or three vanishing stiffnesses, which behave differently from one another. With exactly two vanishing stiffnesses, the defective zero eigenvalue permits unbounded reduced motion (Appendix~\ref{app:linear}). If all three vanish, the centered equation $\delta\ddot\vx=2\omega\mJ\,\delta\dot\vx$ has only bounded solutions despite $c_0=0$.

The simplest of the four inequalities is the one on $c_2=8-2\bar\kappa$, which bounds the mean stiffness: spectral stability requires $\bar\kappa\le4$. Since the weights $\mu_k/(2\mu)$ are positive and sum to one, three stiffnesses above 4 always violate this bound: a triangle whose three attractions all fall off faster than $r^{-3}$ is unstable, regardless of its masses and shape. For a common law $g=r^{-a}$, $\kappa_k=a+2$, and the bound gives the instability for $a>2$ proved by \citet[][Theorem~1]{Santoprete} for all relative equilibria of any number of bodies. The condition $c_0\ge0$, also necessary, can fail even for $\bar\kappa<4$, and we return to it in Sect.~\ref{sec:energy}.

For Newtonian gravity, the criterion reduces to Eq.~(\ref{eq:routh}). In that case all three stiffnesses equal 3, so $\bar\kappa=3<4$. On the equilateral triangle, the cubic factors as $P_3(z)=(z+1)(z^2+z+\tfrac{27}4f)$, and Eq.~(\ref{eq:criterion}) gives $27f\le1$. The two frequencies of the quadratic factor approach each other as $f$ increases. At the limit $27f=1$ of \citet{Gascheau} they coincide, and the double root $z=-\tfrac12$ gives a Jordan block at frequency $\omega/\sqrt2$. For $27f>1$, the quadratic discriminant $1-27f<0$ gives oscillatory growth. \citet{Hu14} record the earlier result that the circular Lagrange solution is linearly stable exactly for $27f<1$ and is ``only spectrally stable and not linearly stable'' at $27f=1$.

The distinction between spectral and linear stability matters when we compare the criterion with previous work. \citet[][Lemma~5.2]{Hernandez15} apply the test of part (i) to the cubic of their spheroid problem, and their algorithm (pp.~239--240 and Table~1) calls an equilibrium linearly stable if this cubic has only real, strictly negative roots, accepting double roots without testing diagonalizability. This condition is Eq.~(\ref{eq:criterion}) with $c_0>0$. It differs from linear stability only where $\Disc(P_3)=0$, since a repeated root then has a nontrivial Jordan block by Theorem~\ref{thm:criterion}(ii), as at the Newtonian limit $27f=1$.

\subsection{Equal stiffness}\label{sec:equal}

The cubic simplifies when the three stiffnesses are equal. This case includes a common law on the equilateral triangle and a single power law, with any couplings, on any triangle (the first three rows of Table~\ref{tab:laws}), and therefore the classical criteria. The cubic then has a factor $z+4-\kappa$, which is the Newtonian $z+1$ at $\kappa=3$.

\begin{corollary}[equal stiffness]\label{cor:equal}
(a) If $\kappa_1=\kappa_2=\kappa_3=\kappa$, then for every triangle and all masses
\begin{equation}\label{eq:factorEqual}
P_3(z)=(z+4-\kappa)\Big(z^2+(4-\kappa)\,z+\kappa^2\frac{W}{\mu^2}\Big),
\end{equation}
and the relative equilibrium is spectrally stable if and only if
\begin{equation}\label{eq:routhGeneral}
\kappa<4\qquad\text{and}\qquad4\,\kappa^2\,W\le(4-\kappa)^2\mu^2 .
\end{equation}
For $\kappa\ne0$, linear stability holds exactly when $\kappa<4$ and the second inequality is strict. For $\kappa=0$, it always holds.

(b) Let $g_k=\alpha_kr^{-a}$ with pair-dependent constants, $a\ne0,-2$, and $a\alpha_k>0$. Every triangular relative equilibrium of these laws has $\kappa_k=a+2$ and is spectrally stable if and only if
\begin{equation}\label{eq:routhHom}
a<2\qquad\text{and}\qquad W\le\frac{\mu^2}4\Big(\frac{2-a}{2+a}\Big)^2 .
\end{equation}
It is linearly stable if and only if both inequalities are strict.
\end{corollary}

\begin{proof}
(a) Equal stiffnesses give $\bar\kappa=\kappa$, $E_m=\kappa^2$, $E_\sigma=\kappa^2W/\mu^2\ge0$, and $E_W=\kappa E_\sigma$. Equation~(\ref{eq:c0}) gives $c_2=2(4-\kappa)$, $c_1=(4-\kappa)^2+E_\sigma$, and $c_0=(4-\kappa)E_\sigma$, which are the coefficients of the product in Eq.~(\ref{eq:factorEqual}). Its roots are real and nonpositive exactly when $\kappa\le4$ and $(4-\kappa)^2\ge4E_\sigma$. If $\kappa=4$, then $W>0$ gives $E_\sigma>0$, contradicting the second condition. Since $\Disc(P_3)=E_\sigma^2[(4-\kappa)^2-4E_\sigma]$, Theorem~\ref{thm:criterion} gives the strict test $\kappa<4$, $(4-\kappa)^2>4E_\sigma$ for $\kappa\ne0$. The remark after Theorem~\ref{thm:criterion} covers $\kappa=0$. (b) With $\psi_k=a\alpha_kr^{-a-2}$, Eq.~(\ref{eq:kappa}) gives $\kappa_k=a+2\ne0$. Dividing the second inequality of Eq.~(\ref{eq:routhGeneral}) by $4\kappa^2$ gives the bound in Eq.~(\ref{eq:routhHom}).
\end{proof}

The linear factor of Eq.~(\ref{eq:factorEqual}) describes a change of size at fixed shape. Indeed, the derivative of $\nabla U$ under a change of scale, $\Hess U(\vx_*)\,\vx_*$, gives the $i$th block of $\mC\vx_*$ as $\mu^{-1}\sum_{j\ne i}m_j\,(\kappa_{ij}-1)\,(\vx_i-\vx_j)$, where $\kappa_{ij}$ is the stiffness of pair $\{i,j\}$. As in Eq.~(\ref{eq:cc}), $\vx_*$ is an eigenvector of $\mC$ exactly when $\kappa_1=\kappa_2=\kappa_3=\kappa$, giving $\mC\vx_*=(\kappa-1)\,\vx_*$. Rotational invariance of $U$ gives $\mC\mJ\vx_*=-\mJ\vx_*$. The plane spanned by $\vx_*$ and $\mJ\vx_*$ is then invariant under $\mL(\nu)$, whose determinant on it is $z\,(z+4-\kappa)$. For $\kappa<4$ the mode $z=\kappa-4$ therefore oscillates at $\omega\sqrt{4-\kappa}$, the epicyclic frequency of a circular orbit of rate $\omega$ under a central force proportional to $r^{1-\kappa}$. The condition $\kappa<4$ is thus the classical one for the stability of circular orbits, which requires a force decaying more slowly than $r^{-3}$. The quadratic factor describes the two motions that change the shape, and the masses and the angles enter it through $W$ alone.

\citet[][pp.~297--298]{Moeckel92} factors $G$ on invariant subspaces for Newtonian gravity and obtains $z(z+1)$ on this plane, and \citet{Santoprete}, \citet{AlfaroPC}, and \citet{Santos27} use the same plane in their analysis of the equilateral triangle. The plane is invariant for every equal-stiffness triangle and for no other, since its invariance and the symmetry of $\mM\mC$ make $\vx_*$ an eigenvector of $\mC$. This route to a factorization is therefore closed when the stiffnesses differ, as they do for oblate bodies or for mass-dependent coefficients, and the cubic of Theorem~\ref{thm:main} is then needed in full.

Corollary~\ref{cor:equal} contains the earlier criteria as special cases. On the equilateral triangle, $W=\tfrac34\mu^2f$ and Eq.~(\ref{eq:routhGeneral}) reads $\kappa<4$ and $3\kappa^2f\le(4-\kappa)^2$. At $\kappa=3$ this is the threshold $27f=1$ of \citet{Gascheau}. For a power law it gives the two conditions of \citet{Routh}, the second of which is also in \citet[][Eq.~20]{Santoprete} and, as necessary for gyroscopic stabilization, in \citet[][Eqs.~5.2 and 5.6]{Tkhai96}. For a sum of two attractive powers, with $\kappa$ from Eq.~(\ref{eq:kappatheta}), it gives the conditions of \citet[][p.~32]{Santoprete}, $\kappa<4$ and his Eq.~(33), and for an arbitrary common law the criterion of \citet[][Theorem~6.12]{Santos27}, whose two parameters are $\kappa-1$ and $f$ in our notation and whose bound agrees with ours for $\kappa\ne0$. For equal masses, $W=\mu^2/4$ reduces Eq.~(\ref{eq:routhGeneral}) to $\kappa\le2$ \citep[][Remark~6.15]{Santos27}, so that three equal masses are unstable under Newtonian gravity and under every sum of two attractive powers with positive exponents. Away from the equilateral triangle, part (b) at $a=1$ gives $36W\le\mu^2$, in which $W$ takes the place of the mass parameter. This is the bound of \citet[][Theorem~2]{AlfaroPC} and \citet[][Corollary~1.2(iii)]{ZhouLong} for charged triangles, and it also applies to radiation pressure (Sect.~\ref{sec:pairG}). These statements differ in the notion of stability they use and in whether they include the boundary, where the equilibrium is spectrally stable and linearly unstable.

\subsection{Restricted limit}
\label{sec:restricted}

A second factorization occurs when the third body becomes a particle of negligible mass, $m_3\to0$ at fixed $m_1$, $m_2$, angles, and stiffnesses. This is the limit of the restricted problems of Sect.~\ref{sec:intro}, in which the primaries exert forces on particle 3 and move independently of it, as for an asteroid or a dust grain. The mass fractions of the primaries are $\mh_2=m_2/(m_1+m_2)$ and $\mh_1=1-\mh_2$. Let
\begin{equation}\label{eq:P2}
\begin{aligned}
P_2(z)&=z^2+(4-\kappa_{\rm p})\,z+Q_{\rm p},\\
\kappa_{\rm p}&=\mh_2\,\kappa_1+\mh_1\,\kappa_2,\qquad Q_{\rm p}=\kappa_1\kappa_2\,\mh_1\mh_2\,\sin^2A_3 .
\end{aligned}
\end{equation}
Each stiffness in $\kappa_{\rm p}$ carries the mass fraction of the primary exerting that force (body 2 for $\kappa_1$, body 1 for $\kappa_2$). The angle at the particle is $A_3$. The stiffness $\kappa_3$ of the force between the primaries does not appear in $P_2$. The same quadratic follows directly for a massless particle. Indeed, fix the primaries at $\vx_1,\vx_2$ in the frame rotating at $\omega$ about their center of mass ($m_1\vx_1+m_2\vx_2=0$). For any smooth $g_1,g_2$, the two accelerations on the particle $m_1\psi_2(|\vx_3-\vx_1|)\,(\vx_1-\vx_3)$ and $m_2\psi_1(|\vx_3-\vx_2|)\,(\vx_2-\vx_3)$ give
\begin{equation}\label{eq:restricted}
\begin{aligned}
&\ddot\vx_3-2\omega\,\mj\,\dot\vx_3=\nabla U_{\rm p}(\vx_3),\\
&U_{\rm p}=\tfrac12\omega^2|\vx_3|^2+m_1g_2(|\vx_3-\vx_1|)+m_2g_1(|\vx_3-\vx_2|).
\end{aligned}
\end{equation}
These particle forces require neither a reaction on the primaries nor a relation to the force between them. With the primaries on their circular orbit, a small displacement of the massless particle from a stable triangular point generally excites two oscillations in the rotating frame. When $P_2$ has two distinct negative roots, each root $z$ gives an oscillation of frequency $\omega\sqrt{-z}$. The larger root therefore gives the slower oscillation.

The separation of the primaries can itself oscillate about its circular value. For $\kappa_3<4$, its radial frequency is $\omega\sqrt{4-\kappa_3}$, the epicyclic frequency of Sect.~\ref{sec:equal} for the force between the primaries. We call the coincidence of this frequency with the lower particle frequency the \emph{slow resonance} and its coincidence with the higher one the \emph{fast resonance}.

Corollary~\ref{cor:restricted} shows that the cubic of the full problem splits in the limit into the factor $z+4-\kappa_3$ of this radial oscillation and the quadratic $P_2$ of the particle, and it gives the stability criterion of the particle. Its last part answers the question that the two resonances raise: \textit{How does a small but positive particle mass affect the stability of the triangle at either resonance?}

\begin{corollary}[restricted limit]\label{cor:restricted}
(i) For fixed $m_1$, $m_2$, angles, and stiffnesses,
\begin{equation}\label{eq:P3limit}
\lim_{m_3\to0}P_3(z)=(z+4-\kappa_3)\,P_2(z).
\end{equation}

(ii) A point $\vx_{3*}$ off the line of the primaries, at the distances $r_1$ from body 2 and $r_2$ from body 1, is an equilibrium of Eq.~(\ref{eq:restricted}) if and only if $\psi_1(r_1)=\psi_2(r_2)=\omega^2/(m_1+m_2)$. The characteristic polynomial of the equations linearized there is $\omega^4P_2(\lambda^2/\omega^2)$.

(iii) This equilibrium is spectrally stable if and only if
\begin{equation}\label{eq:restrictedcrit}
\kappa_{\rm p}\le4,\qquad Q_{\rm p}\ge0,\qquad(4-\kappa_{\rm p})^2\ge4\,Q_{\rm p}.
\end{equation}
All solutions of the linearized equations are bounded if and only if the three inequalities are strict or $\kappa_1=\kappa_2=0$.

(iv) Fix primary masses $m_1,m_2>0$, the angles of a noncollinear triangle, and stiffnesses with $\kappa_1,\kappa_2>0$. Suppose that $P_2$ has two distinct negative roots, that one of them, the resonant root $z_{\rm r}$, equals $\kappa_3-4$, and let $z_{\rm n}$ be the other. Put $\varepsilon=m_3/(m_1+m_2)$. For all sufficiently small $\varepsilon>0$, a relative equilibrium with these primary masses, angles, and stiffnesses is spectrally unstable if the binary resonates with the slow particle mode ($z_{\rm r}>z_{\rm n}$), and linearly and strongly stable if it resonates with the fast mode ($z_{\rm r}<z_{\rm n}$).
\end{corollary}

The proof is at the end of Appendix~\ref{app:linear}. The quadratic $P_2$ contains the restricted criteria that motivate this work. For $\kappa_1=\kappa_2=3$, $P_2(z)=z^2+z+9\,\mh_1\mh_2\sin^2A_3$. Radiation pressure scales each attraction by a constant, leaving both stiffnesses at 3 (Sect.~\ref{sec:pairG}). At the triangular points, $P_2(z)=0$ is the characteristic equation of \citet[][Eq.~9]{Schuerman80}. For an oblate larger primary (Sect.~\ref{sec:oblate}), the characteristic equation of \citet[][Eq.~14]{Subbarao75} reads $P_2(\lambda^2/\omega^2)=0$ in our units.

In both examples, $P_2$ describes the particle with the primaries on their circular orbit. The other factor in Eq.~(\ref{eq:P3limit}) accounts for their radial oscillation. Suppose the angles and stiffnesses converge as $m_3\to0$. If the inequalities of Eq.~(\ref{eq:restrictedcrit}) are strict in the limit, the particle has two distinct nonzero oscillation frequencies. If, in addition, $\kappa_3<4$ and $P_2(\kappa_3-4)\ne0$ in the limit, the radial frequency differs from both. The three simple negative roots of the limiting cubic then remain real, distinct, and negative for all sufficiently small $m_3>0$, and the triangle is linearly stable. If $\kappa_3>4$ or an inequality is violated in the limit, the triangle is spectrally unstable for all sufficiently small $m_3>0$.

Once the particle has mass, its displacement also perturbs the motion of the primaries. At resonance, continuity alone does not determine whether the resulting oscillations remain bounded. To see why the two resonances differ, let $P_3(z,\varepsilon)$ denote the cubic at the mass ratio $\varepsilon$ of part (iv), so that $P_3(z,0)=(z-z_{\rm r})^2(z-z_{\rm n})$. Under the hypotheses of part (iv), $p=\partial_\varepsilon P_3(z_{\rm r},0)>0$ (Appendix~\ref{app:linear}). Hence a small positive particle mass raises the value of the cubic at $z_{\rm r}$ in both cases.

At the slow resonance ($z_{\rm r}>z_{\rm n}$), the cubic has a local minimum at $z_{\rm r}$. As this minimum rises above zero, the two nearby roots become nonreal and some perturbations grow exponentially. At the fast resonance ($z_{\rm r}<z_{\rm n}$), it is a local maximum that rises above zero. The two roots then separate along the negative real axis and the linearized motion stays bounded. In Sect.~\ref{sec:resonance} we obtain both resonances at the same primary mass ratio by varying the quadrupole of one body.

\section{Energy minima and rotation-stabilized triangles}\label{sec:energy}

Among the four inequalities of Eq.~(\ref{eq:criterion}), $c_0\ge0$ has a direct physical meaning. When $c_0=-z_1z_2z_3$ vanishes, an internal mode has zero frequency, and this event can be located by following the triangle as its rotation rate changes at fixed masses and pair laws. Assume all $\kappa_k\ne0$. Then $\psi_k'(r_k)=-\kappa_k\psis/r_k\ne0$, so Eq.~(\ref{eq:cc}) determines each side locally as a function of the rotation rate, with $\dd\ln r_k/\dd\ln\omega=-2/\kappa_k$. For $\kappa=3$, this is Kepler's third law, $r\propto\omega^{-2/3}$. In rigid rotation, the angular momentum $\Lc=-\vy\T\mJ\vx$ equals $\omega I$, where $I=\vx_*\T\mM\vx_*=\mu^{-1}\sum_km_{k+1}m_{k+2}\,r_k^2$ is the moment of inertia about the center of mass. Along the family
\begin{equation}\label{eq:dlnL}
\frac{\dd\ln\Lc}{\dd\ln\omega}=1-4\sum_k\frac{\rho_k}{\kappa_k},\quad
\rho_k=\frac{m_{k+1}m_{k+2}\,r_k^2}{\sum_jm_{j+1}m_{j+2}\,r_j^2}.
\end{equation}
Here $\rho_k$ is the fraction of $I$ contributed by pair $k$. The sine law $r_k=2r_{\rm circ}\sin A_k$, with circumradius $r_{\rm circ}$, gives $\rho_k=\sigma_k/W$ and $W=\mu I/(4r_{\rm circ}^2)$. Substituting in $c_0=\mu^{-2}\kappa_1\kappa_2\kappa_3\sum_k\sigma_k\,(4-\kappa_k)/\kappa_k$ from Eq.~(\ref{eq:c0}) gives
\begin{equation}\label{eq:c0L}
c_0=-\frac{\kappa_1\kappa_2\kappa_3\,W}{\mu^2}\,\frac{\dd\ln\Lc}{\dd\ln\omega}.
\end{equation}

Equation~(\ref{eq:c0L}) relates the constant coefficient of the cubic to a property of the family that requires no linearization, the variation of its angular momentum with its rotation rate. Since $W,\Lc>0$, $c_0$ has the sign of $-\kappa_1\kappa_2\kappa_3\,\dd\Lc/\dd\omega$. The condition $c_0>0$, which linear stability requires, therefore demands that the angular momentum decrease with the rotation rate when the stiffness product is positive (in particular, when all stiffnesses are positive), and that it increase when the product is negative. An internal frequency vanishes, $c_0=0$, exactly at the stationary points of $\Lc(\omega)$, where Theorem~\ref{thm:criterion} gives linear instability.

Angular momentum also constrains the energy available to a perturbation, and this constraint separates two ways in which a triangle can be stable. Let $\Ec=\tfrac12\vy\T\mM^{-1}\vy-U(\vx)$ be the energy. At equilibrium $H=\Ec-\omega\Lc$ is critical (Sect.~\ref{sec:model}), so that the triangle is a critical point of the energy among the states of equal angular momentum. In the center-of-mass frame, the center of mass and total momentum stay zero. Fixing the angular momentum and identifying states related by a rotation gives the \emph{reduced energy}. Its Hessian acts on six independent perturbations at fixed angular momentum to first order (Appendix~\ref{app:krein}). If this Hessian is positive definite, the triangle is a minimum of the reduced energy, and the conservation of energy alone confines the motion near it. If it is not, the triangle is a saddle, and some oscillations can lower the energy. Indeed, a linear perturbation $\vxi=(\delta\vx,\delta\vy)$ conserves $\tfrac12\vxi\T\Hess H\,\vxi$, evaluated at equilibrium, and for a single oscillation at $\omega\,\Omega_s$ this quantity is its \emph{mode energy}. Increasing the amplitude of a pure negative-energy mode lowers its quadratic energy. Proposition~\ref{prop:energy} counts the negative directions of the reduced energy from the signs of the stiffnesses and of $c_0$.

\begin{proposition}[energy minima and rotation-stabilized triangles]\label{prop:energy}
Let $\vx_*$ be a noncollinear relative equilibrium with $\kappa_k\ne0$ for $k=1,2,3$ and $c_0\ne0$, considered in the center-of-mass frame, and let $n_+$ be the number of positive stiffnesses.

(i) The reduced-energy Hessian is nondegenerate. Its index, the number of negative eigenvalues, is
\begin{equation}\label{eq:index}
\ind=n_+-\big[\,c_0\,\kappa_1\kappa_2\kappa_3>0\,\big],
\end{equation}
where the bracket is 1 if the inequality holds and 0 otherwise.

(ii) If $n_+\le1$, the relative equilibrium is linearly stable if and only if $c_0>0$. The reduced energy then has a nondegenerate minimum, and the equilibrium is nonlinearly stable modulo rotations: for every rotation-invariant neighborhood $\mathcal{U}$ of the circle obtained by rotating the equilibrium $(\vx_*,\vy_*)$ about the origin, there is a neighborhood $\mathcal{U}_0$ of $(\vx_*,\vy_*)$ such that every solution that starts in $\mathcal{U}_0$ remains in $\mathcal{U}$. If all $\kappa_k<0$, then $c_0>0$.

(iii) If $n_+\ge2$ and the relative equilibrium is linearly stable, then $c_0>0$, $\ind=2$, and exactly one of the three modes has negative energy. It is the slowest or the middle one.
\end{proposition}

Proposition~\ref{prop:energy} is proved in Appendix~\ref{app:krein}. Under its hypotheses, the index is odd exactly when $c_0<0$, and the cubic then has a positive root. This illustrates the odd-index obstruction to gyroscopic stabilization \citep[][Theorem~4]{KM07}: rotation cannot stabilize a saddle with an odd number of negative directions. The two stable cases are of a different nature. In case (ii), a minimum of the energy at fixed angular momentum confines the motion near the rotating triangle independently of the Coriolis force. This case needs at least two negative stiffnesses, which short-range repulsion provides where $\psi$ rises toward its maximum, as for the Lennard-Jones law and the laws with a repulsive term of Table~\ref{tab:laws} (Sect.~\ref{sec:nonmonotone} and Appendix~\ref{app:lj}). For the equilateral triangle under a common attractive force proportional to $r^{1-\kappa}$ with $\kappa\ne2$, \citet[][Theorem~1]{Tkhai96} proves secular stability for all masses when $\kappa<0$, and his degrees of instability, 2 for $0<\kappa<4$ and 3 for $\kappa>4$, agree with Eq.~(\ref{eq:index}).

In case (iii), by contrast, the triangle is a saddle of the energy, yet the Coriolis force can keep the linearized motion bounded. We call such a triangle \emph{rotation-stabilized}, an instance of gyroscopic stabilization. This is the case of celestial mechanics: Newtonian gravity has three positive stiffnesses ($\kappa_k=3$), and so do radiation pressure, oblate bodies, and the attractive laws of Manev and Schwarzschild type (Table~\ref{tab:laws}). The power-law count of \citet[][p.~352]{Tkhai96} gives the Newtonian index of two, and \citet[][p.~14419]{Schmah06} state that the energy-momentum test is therefore inconclusive. Indeed, a positive-definite reduced Hessian would prove nonlinear stability modulo rotations, whereas here it has two negative directions. Linear stability alone therefore leaves nonlinear stability open, and what is known beyond it concerns the Newtonian triangle. For a spectrally stable Newtonian triangle outside six resonant cases, \citet{Yu19} proves that invariant tori fill a fraction tending to one of shrinking neighborhoods of the equilibrium, and stability over exponentially long times for almost every spectrally stable choice of masses.

An energy saddle also changes how the triangle responds to dissipation, since a mode of negative energy can grow as it loses energy. By the Thomson-Tait-Chetayev theorem \citep[][Theorem~3]{KM07}, arbitrarily weak dissipation destabilizes an equilibrium that owes its stability to a gyroscopic force such as the Coriolis force, provided the dissipation is complete, that is, its power is negative definite in the velocities. A drag proportional to the velocity in the rotating frame is of this kind, and it makes the triangular points of the restricted problem unstable \citep[][Eqs.~117--119]{Murray94}. A drag on the inertial velocity is not, because it acquires a position-dependent term in the rotating frame \citep[][Eqs.~18 and 19]{Murray94}, so that its power there can have either sign, and the outcome then depends on the law. Poynting-Robertson drag, which is of this second kind \citep[][Eqs.~16 and 17]{Schuerman80}, makes the triangular points unstable \citep{Chernikov70,Schuerman80,Murray94}, whereas a drag proportional to the inertial velocity can make them asymptotically stable \citep[][Eq.~114 and p.~479]{Murray94}. Each drag law therefore requires its own stability calculation.

Combining the results of Sects.~\ref{sec:model}--\ref{sec:energy}, we can now test the stability of a triangle under conservative pair forces from its masses, its sides, and its pair laws alone, in four steps.
\begin{enumerate}
\item Check that the three values $\psi_k(r_k)$ are equal and positive (Eq.~(\ref{eq:cc})), which gives $\omega^2=\mu\psis$. Compute the stiffnesses from Eq.~(\ref{eq:kappa}), the angles from the sides, and $c_2$, $c_1$, $c_0$ from Eq.~(\ref{eq:c0}).
\item The triangle is spectrally stable if and only if the inequalities of Eq.~(\ref{eq:criterion}) hold. Linear stability holds exactly when all four are strict or all stiffnesses vanish.
\item If no stiffness vanishes and at most one is positive, $c_0>0$ alone is equivalent to linear stability, and the triangle is then nonlinearly stable modulo rotations in the center-of-mass frame.
\item If no stiffness vanishes, $c_0\ne0$, and at least two stiffnesses are positive, Eq.~(\ref{eq:index}) gives a saddle, so the energy does not confine the motion. A linearly stable triangle then has one mode of negative energy, the slowest or the middle one, and its nonlinear stability and its response to dissipation are not settled by the linear analysis.
\end{enumerate}

\section{Applications to specific interactions}\label{sec:applications}

The test of Sect.~\ref{sec:energy} takes three inputs, the masses, the angles, and the stiffnesses, and a given physical effect need not change all of them. Radiation pressure changes the angles at fixed stiffness (Sect.~\ref{sec:pairG}), and oblateness changes both (Sect.~\ref{sec:oblate}). A two-term law common to the three pairs changes the stiffness at fixed angles (Sect.~\ref{sec:uniform}), and both change again when its coefficients depend on the pair (Appendix~\ref{sec:manev}). A repulsive second term, finally, allows two lengths for each side (Sect.~\ref{sec:nonmonotone}).

\subsection{Radiation pressure and pair-dependent couplings}\label{sec:pairG}
The simplest departure from Newtonian gravity keeps the inverse-square law on each side and changes only its coupling, $g_k=\alpha_k/r$. The stiffness then remains 3 on every side, but the angles can change. The side equation $\omega^2r_k^3=\mu\alpha_k$ admits a triangle precisely when all $\alpha_k>0$ and the lengths $\alpha_k^{1/3}$ satisfy the strict triangle inequalities. Since the three stiffnesses are equal, Corollary~\ref{cor:equal} applies, and the geometry enters its strict stability condition $36W<\mu^2$ through $W$ alone.

Radiation pressure provides such a change of coupling for a particle orbiting two luminous primaries. In the conservative problem the attraction of each primary is reduced by a constant factor between zero and one. In units of the binary separation $r_3$, the side equation makes this factor the cube of the particle's distance from that primary, $r_2^3$ for primary~1 and $r_1^3$ for primary~2. Both distances are then at most one, and a triangle exists when $r_1+r_2>1$. If $A_3$ is the angle at the particle, its linear stability requires $36\mh_1\mh_2\sin^2A_3<1$ (Corollary~\ref{cor:restricted}; \citealt[][Eqs.~4 and 9]{Schuerman80}). \citet[][p.~180]{Chernikov70} gives the strict inequality for one luminous primary, whereas \citet[][Eq.~11]{Schuerman80} and \citet[][Eq.~30]{Simmons85} include equality, where the repeated frequency gives unbounded linear motion.

Let $u=\min(\mh_1,\mh_2)$. The condition for linear stability is most restrictive at $A_3=\pi/2$. Maximizing $\sin^2 A_3$ gives the limiting mass fraction $u_{\rm rad}=(1-\sqrt{8/9})/2\simeq0.02860$ found by \citet[][Eq.~13]{Schuerman80} and \citet[][p.~168]{Simmons85}. For $u<u_{\rm rad}$ every existing triangular point is linearly stable. The Newtonian equilateral triangle is linearly stable for $u<u_{\rm N}=(1-\sqrt{23/27})/2\simeq0.03852$. Thus radiation pressure lowers the mass fraction that guarantees stability for all admissible angles by about a quarter \citep[cf.][p.~339]{Schuerman80}.

As long as the triangle exists, radiation pressure can destroy Newtonian linear stability only for $u_{\rm rad}\le u<u_{\rm N}$. It can also stabilize a triangular point for $u\ge u_{\rm N}$. With two luminous primaries, taking $r_1=r_2$ just above $1/2$ makes $A_3$ approach $\pi$, so that $36u(1-u)\sin^2 A_3$ tends to zero. Velocity-dependent radiation drag requires the separate analysis in Sect.~\ref{sec:energy}.

\subsection{Oblate bodies}\label{sec:oblate}
Unlike radiation pressure, the quadrupole of an oblate body changes both the equilibrium distances and the stiffnesses. For spin axes normal to the orbital plane we retain the monopole and each body's axisymmetric quadrupole. In units in which the gravitational constant is one, the force function of the pair $\{i,j\}$ in the equatorial plane is then
\begin{equation}\label{eq:oblatepair}
 g_{ij}=\frac1r+\frac{C_i+C_j}{r^3},\qquad C_i=\tfrac12J_{2,i}R_i^2 ,
\end{equation}
where $J_{2,i}$ is the quadrupole coefficient of body $i$ and $R_i$ the reference radius to which its value refers. The triangles of this model are known. \citet[][Eq.~3.13, Proposition~3.1 and Corollary~3.2]{Burgos20} found a generally scalene triangle for three oblate bodies at fixed moment of inertia and an isosceles triangle for one oblate body. At fixed $\omega$, the pair coefficients $C_i+C_j$ satisfy the weak triangle inequalities for $C_i\ge0$. Lemma~\ref{lem:existence} then gives a unique set of noncollinear side lengths, with stiffness $3+6(C_i+C_j)/(r_{ij}^2+3(C_i+C_j))$ for pair $\{i,j\}$. No stiffness is then below its Newtonian value 3, and each returns to it at large separation.

\begin{figure*}
\centering\includegraphics[width=0.92\hsize]{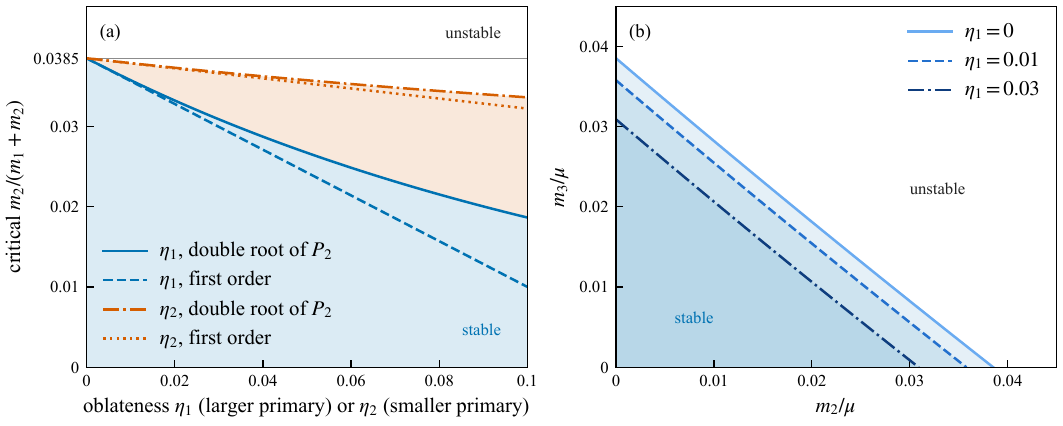}
\caption{Stability of the triangle when one body is oblate, for motion in the plane and in the quadrupole approximation of Eq.~(\ref{eq:oblatepair}). Shaded regions are linearly stable. Left: restricted limit. The curves give the critical mass fraction of the smaller primary as a function of the oblateness parameter of the larger primary ($\eta_1$, blue) or of the smaller primary ($\eta_2$, orange). The particle is linearly stable below the blue curve whichever primary is oblate (blue shading), and between the two curves only if the oblate primary is the smaller one (orange shading). The solid and dash-dotted curves are double roots of the particle quadratic $P_2$, located numerically. The dashed and dotted lines are their first-order expansions, with slopes $-(1+13/\sqrt{69})/9$ and $(1-13/\sqrt{69})/9$. The horizontal line gives the Newtonian value. Right: three finite masses with body 1 oblate, for $\eta_1=0,0.01,0.03$. Each curve is a boundary of linear stability, a double root of the finite-mass cubic located numerically along rays of fixed $m_2/m_3$. In a scan of each ray up to $m_2+m_3=\mu/2$, the linearly stable triangles are those between the origin and the boundary. The three shadings overlap, so that the darkest region is stable for all three values of $\eta_1$.}
\label{fig:oblate}
\end{figure*}

\subsubsection{The stability boundary at small oblateness}
To follow the stability boundary away from the Newtonian triangle, let $d_{\rm N}=\psis^{-1/3}$ be its unperturbed side length at the chosen rotation rate. Write $\eta_i^{(0)}=2C_i/d_{\rm N}^2$ and $\eta=\max_i|\eta_i^{(0)}|$. Equation~(\ref{eq:cc}) gives $r_{ij}/d_{\rm N}=1+(\eta_i^{(0)}+\eta_j^{(0)})/2+O(\eta^2)$ and hence $\kappa_{ij}=3+3(\eta_i^{(0)}+\eta_j^{(0)})+O(\eta^2)$ for pair $\{i,j\}$. Inserting these sides, their angles and their stiffnesses into Eq.~(\ref{eq:disc}) gives the critical value $f_{\rm c}$ of the mass parameter,
\begin{align}
 f_{\rm c}&=\tfrac1{27}-\sum_k\eta_k^{(0)} L_k+O(\eta^2),\nonumber\\
 L_k&=6\Big(\frac{m_k}{\mu}\Big)^2-\frac{52}{9}\,\frac{m_k}{\mu}+\frac{22}{81}.\label{eq:oblateshift}
\end{align}
The coefficients $L_k$ are evaluated at masses on the Newtonian boundary $f=1/27$. There the unperturbed discriminant $(1-27f)(27f/4)^2$ vanishes and the three coefficient inequalities remain strict, so the stable side is locally $f<f_{\rm c}$. Each mass fraction on that boundary satisfies $(m_k/\mu)(1-m_k/\mu)\le1/27$. On both intervals of $m_k/\mu$ allowed by this inequality, $L_k>0$. Making any one body oblate therefore lowers the threshold to first order: a triangle with $f_{\rm c}<f<1/27$ is linearly stable for point masses and unstable once oblateness is included.

The case of a single oblate body can be compared exactly with the restricted problem of \citet{Subbarao75}. If only body $i$ is oblate, the two sides meeting at that body are equal legs, $r_{i+1}=r_{i+2}$, and we define $\eta_i=2C_i/r_{i+1}^2$ with their exact length. Using it in place of the Newtonian length $d_{\rm N}$ changes Eq.~(\ref{eq:oblateshift}) only at second order. For $i=1$ set $v=3C_1/r_2^2=3\eta_1/2$. The base-to-leg ratio is $r_1/r_2=(1+v)^{-1/3}$. The base retains stiffness 3, while the legs have $\kappa_{\rm s}=(3+5v)/(1+v)$.

Figure~\ref{fig:oblate} shows how the boundary moves in this case, in the restricted limit (left panel) and for three finite masses (right panel), with the linearly stable regions shaded. For an oblate larger primary, their oblateness parameter is our $\eta_1$ and their characteristic equation is $P_2=0$ (Sect.~\ref{sec:restricted}). The double root of $P_2$ accordingly reproduces the eleven critical mass fractions that they tabulate from their Eq.~(19), to the twelve digits printed, and the slope of our first-order expansion is that of their Eq.~(21). At $\eta_1=0.01$, the exact and the first-order values for the smaller primary are $0.035782$ and $0.035671$. A binary whose smaller primary holds a fraction $0.037$ of the mass, for example, has stable triangular points if both primaries are spherical and unstable ones if the larger primary has $\eta_1=0.01$. In the left panel, an oblate smaller primary lowers the critical fraction several times less than an oblate larger one, which leaves the orange band, in which the particle is stable only if the oblate primary is the smaller one. 

For three finite masses, consider the diagonal $m_2=m_3$ in the right panel. If $q=(m_2+m_3)/\mu$, then $f=q-3q^2/4$. At the Newtonian boundary let $q_0$ be the smaller solution of $f=1/27$. Equation~(\ref{eq:oblateshift}) gives
\begin{equation*}
 q_{\rm c}=q_0-\frac{L_1}{1-3q_0/2}\eta_1+O(\eta_1^2),
\end{equation*}
with $L_1$ evaluated at $m_1/\mu=1-q_0$. Here $q_0\simeq0.0381273$ and the slope is $-0.281407$ to six decimal places. Thus oblateness lowers the critical combined mass fraction of the two lighter bodies, and the shaded stable region of the right panel shrinks toward the origin as $\eta_1$ increases.

The same one-body formulas extend to a prolate body, $v<0$. \citet{Hernandez15} found numerically an interval $-3/5<v<v_{\rm c}$ of stability for all mass distributions, and the cubic of Theorem~\ref{thm:main} reproduces its upper end, $v_{\rm c}\simeq-0.454629$. For $-7/8<v<-3/5$, where only the base stiffness is positive, the triangles with $c_0>0$ minimize the planar reduced energy, although a vertical perturbation can then grow (Appendix~\ref{app:prolate}). These minima require $|C_1|/r_2^2>1/5$, where higher multipoles may be important.

\subsubsection{A particle of small mass at resonance}
\label{sec:resonance}

Even in the plane, a particle that oscillates about a triangular point need not remain stable when we give it a small mass. For two oblate primaries, \citet[][Proposition~6.1]{Arredondo12} obtain, to leading order, the restricted problem and a harmonic oscillator describing the radial motion of the binary. Their Corollary~6.3 asserts that spectral stability persists for noncritical primary mass ratios. Their proof relies on the eigenvalues remaining nonzero. If the binary and the particle oscillate at the same frequency, however, two imaginary eigenvalues can coincide away from zero and then leave the imaginary axis.

To compare the binary and particle frequencies, we use the units of \citet{Arredondo12}, in which the gravitational constant, the binary separation $r_3$, and $m_1+m_2$ are equal to one. Their domain allows $C_1,C_2\ge0$ with $S=C_1+C_2<1/3$, including one spherical primary \citep[][Eqs.~7--9 and Remark~4.2]{Arredondo12}. The circular binary has $\omega_0^2=1+3S$. In the text following their Eq.~(27), the authors assign this orbital frequency to the oscillator. A radial displacement, however, changes the separation at fixed angular momentum. Differentiating their effective potential (6) twice at unit separation gives the squared \emph{radial} frequency $1-3S$. Hence the binary root $\kappa_3-4$ of Eq.~(\ref{eq:P3limit}) is $-(1-3S)/(1+3S)$.

Can the binary resonate with each of the two particle modes at the same primary mass ratio? Take $m_2=0.02$, $C_1=0$, and a spherical third body ($C_3=0$). We vary $C_2$ to find the resonances. At each resonance we then keep the primary masses, the pair coefficients, and $r_3$ fixed as $m_3$ increases, so that $\omega^2=(1+m_3)(1+3C_2)$. The two sides meeting at body~2 have length $r_1=r_3=1$. Equation~(\ref{eq:cc}) gives $r_2=(1+3C_2)^{-1/3}$, and the stiffnesses are $\kappa_1=\kappa_3=5-2r_2^3$ and $\kappa_2=3$. Since $\cos A_3=r_2/2$, the resonance condition $P_2(\kappa_3-4)=0$ of Eq.~(\ref{eq:P2}) reads $(\kappa_1-4)(\kappa_1-3)+0.06\,\kappa_1(1-r_2^2/4)=0$, that is,
\begin{equation*}
 800r_2^6+6r_2^5-1224r_2^3-15r_2^2+460=0 .
\end{equation*}
The polynomial changes sign across each of the intervals $(0.85355,0.85356)$ and $(0.96953,0.96954)$. Its coefficients have two sign changes, so Descartes' rule of signs gives exactly one root in each interval and no other positive root. Both give $0<C_2=(r_2^{-3}-1)/3<1/3$.

At each resonance, one root of $P_2$ is the binary root, now the resonant root $z_{\rm r}=\kappa_1-4$, and the sum of the roots in Eq.~(\ref{eq:P2}) gives the other, $z_{\rm n}=-0.98(\kappa_1-3)$. The sides and stiffnesses stay fixed as we increase $m_3$ from zero, and $\varepsilon=m_3$ since $m_1+m_2=1$. Substituting $\kappa_3=\kappa_1$ and $\sin^2 A_2=r_2^2(1-r_2^2/4)$ into Eqs.~(\ref{eq:resmass}) and~(\ref{eq:ressplit}) gives
\begin{equation*}
 p=0.98\kappa_1^2(\kappa_1-3)r_2^2(1-r_2^2/4),\qquad D'(0)=-4(z_{\rm r}-z_{\rm n})^3p ,
\end{equation*}
where $D(\varepsilon)$ is the discriminant of the cubic. We use the exact roots of the sextic and round only the values quoted below.

At $r_2\simeq0.85355628$ we find $C_2\simeq0.20268824$, $z_{\rm r}\simeq-0.243731$, and $z_{\rm n}\simeq-0.741144$. Both particle roots are negative and distinct, so the mass ratio is noncritical in the restricted problem \citep[][Eqs.~21 and 22]{Arredondo12}. Yet $z_{\rm r}>z_{\rm n}$, so the binary oscillates at the frequency of the slow particle mode. By Corollary~\ref{cor:restricted}(iv), the triangle is spectrally unstable for every sufficiently small $m_3>0$. This is the one situation in which Corollary~6.3 of \citet{Arredondo12} needs an additional hypothesis, namely that the binary does not oscillate at the frequency of the slow particle mode. Our results confirm its conclusion whenever the radial frequency of the binary differs from both particle frequencies, and also at the fast resonance (Sect.~\ref{sec:restricted}). Disjoint homogeneous spheroids always satisfy the hypothesis, as we show below, so for them the corollary stands.

At this slow resonance we find $p\simeq6.23102$ and $D'(0)\simeq-3.06739$. By Eq.~(\ref{eq:ressplit}), the growth rate in units of $\omega$ is asymptotic to $\sqrt{-p/[4z_{\rm r}(z_{\rm r}-z_{\rm n})]}\sqrt{m_3}\simeq3.585\sqrt{m_3}$.  Corollary~\ref{cor:restricted}(iv) does not say how small the mass must be. Here, direct linearization at the rounded value $C_2=0.20268824$ and $m_3=10^{-8}$ already gives the asymptotic value, $\max\Re(\lambda)/\omega\simeq3.585\times10^{-4}$.

At the second root, $r_2\simeq0.96953904$, the shared root is now the smaller of the two particle roots. We find $C_2\simeq0.03241541$, $z_{\rm r}\simeq-0.822745$, and $z_{\rm n}\simeq-0.173710$. The binary thus resonates with the fast mode. The derivative $p\simeq1.26101$ is again positive, but $z_{\rm r}<z_{\rm n}$ now gives $D'(0)\simeq1.37906>0$. The two frequencies separate, and the triangle is linearly and strongly stable for every sufficiently small $m_3>0$. Both conclusions also hold if the angular momentum, instead of the binary separation, is kept fixed as $m_3$ increases (Appendix~\ref{app:linear}).

Can disjoint homogeneous oblate spheroids reach either resonance? For spheroids at unit separation whose reference radii $R_i$ are their equatorial radii, with polar radii $R_{{\rm pol},i}$, $C_i=(R_i^2-R_{{\rm pol},i}^2)/10$ and $R_1+R_2<1$ give $S<0.1$. In units of $\omega^2$ the squared radial frequency of the binary is $(1-3S)/(1+3S)>7/13$. The squared frequency of the slow particle mode is at most $(4-\kappa_{\rm p})/2\le1/2$, since the oblate stiffnesses are at least 3. This excludes the slow resonance. Disjoint spheroids can reach the fast resonance in the truncated quadrupole model. For example, $R_1=R_{{\rm pol},1}=0.2$, $R_2=0.7$, and $R_{{\rm pol},2}=\sqrt{0.49-10C_2}$ give the required quadrupoles with $R_1+R_2=0.9$.

\begin{figure*}
\centering\includegraphics[width=0.92\hsize]{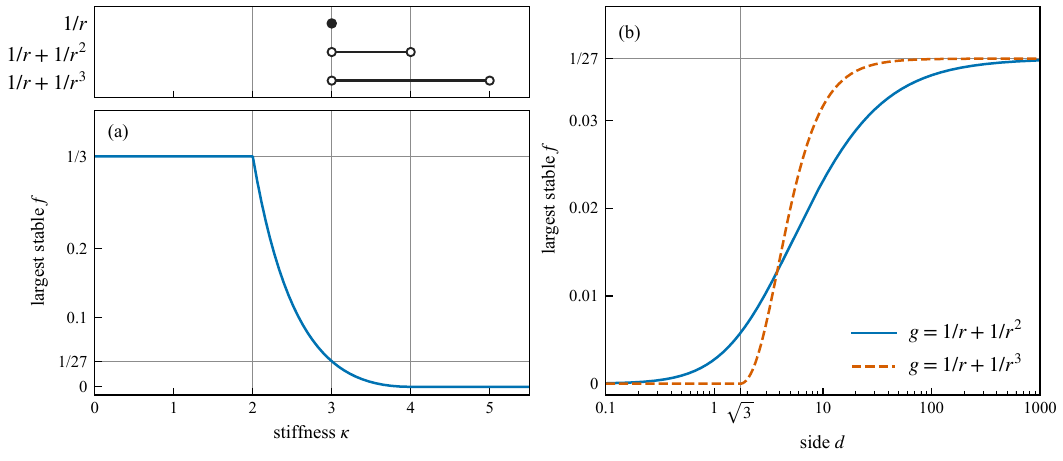}
\caption{Largest value of the mass parameter $f$ of Eq.~(\ref{eq:routh}) for which an equilateral triangle under a common force law is spectrally stable. Left: as a function of the stiffness, from Corollary~\ref{cor:equal}. At $1/3$ every mass triple is admitted and at zero none is. Vertical lines mark the stiffnesses 2, 3, and 4, and the value $1/27$ at $\kappa=3$ is the Gascheau--Routh threshold. The strip above the panel shows the stiffnesses attained by Newtonian gravity (filled circle) and by the Manev and Schwarzschild-type laws $g=r^{-1}+r^{-2}$ and $g=r^{-1}+r^{-3}$; open circles exclude the endpoints. Right: Eq.~(\ref{eq:uniformfc}) for the Manev law ($b=2$, solid) and the Schwarzschild-type law ($b=3$, dashed), plotted against the side length on a logarithmic scale, in units such that the coefficient of the second term is one. The horizontal line is the Newtonian limit and the vertical line marks $d=\sqrt3$, below which the Schwarzschild-type law admits no stable triangle.}
\label{fig:fc}
\end{figure*}

\subsubsection{Solar System examples}\label{sec:solar}

The energy minima and the resonances described above require strong quadrupoles: $|C_1|/r_2^2>1/5$ for the minima and, at $m_2=0.02$ and $C_1=0$, $C_2\simeq0.20269$ and $0.03242$ in units of the squared binary separation for the slow and fast resonances. The bodies of the Solar System are far less oblate, so for them the relevant effect is the first-order shift of the stability boundary in Eq.~(\ref{eq:oblateshift}). We estimate it in two examples. The first is a small companion that shares the orbit of Tethys or Dione around Saturn. The gravity coefficient and reference radius of the planet and the satellite orbits in Tables~6 and 12 of \citet{Jacobson22} give $\eta_1\simeq6.8\times10^{-4}$ at Tethys and $4.2\times10^{-4}$ at Dione. With the restricted slope $-(1+13/\sqrt{69})/9$, the predicted shift is below one percent of the Newtonian critical mass fraction. The oblateness of Saturn could therefore decide the stability of a co-orbital companion only if the satellite held a mass fraction within one percent of the threshold $0.03852$.

The second example is the triangle formed by the Sun, Jupiter, and Jupiter's largest Trojan asteroid, (624)~Hektor. Whereas the Saturnian case is a restricted problem with one oblate primary, here all three bodies are oblate and have finite mass, as in the model of \citet{Burgos20}. With the Sun--Jupiter separation and the physical parameters of their Sect.~5.2, Jupiter has the largest $\eta_i^{(0)}$, about $1.2\times10^{-10}$. To find the stability boundary closest to this system, we vary $q=(m_2+m_3)/\mu$ along the ray on which $m_2/m_3$ is the mass ratio of Jupiter to Hektor, as in the right panel of Fig.~\ref{fig:oblate}, keeping $\mu$ and the $\eta_i^{(0)}$ fixed. With $h=m_3/(m_2+m_3)$, the Newtonian boundary is given by
\begin{equation*}
 q_0-[1-h(1-h)]q_0^2=1/27 .
\end{equation*}
The smaller root is $q_0\simeq0.03852090$. Evaluating the $L_k$ of Eq.~(\ref{eq:oblateshift}) at the boundary mass fractions $(m_1,m_2,m_3)/\mu=(1-q_0,(1-h)q_0,hq_0)$ gives a first-order decrease of $7.94\times10^{-12}$ in $f_{\rm c}$. For the actual masses of the Sun, Jupiter, and Hektor, $27f\simeq0.0257$, so the system lies well inside the linearly stable region.

\subsection{Common two-term laws of Manev and Schwarzschild type}\label{sec:uniform}
In the oblate problem the angles and the stiffnesses change together. A law common to the three pairs separates the two effects, since the triangle then stays equilateral for all masses and only the stiffness can change. The stiffness $\kappa$ then determines how large the mass parameter $f$ can be (Fig.~\ref{fig:fc}, left). Every mass triple is spectrally stable for $\kappa\le2$, and none is for $\kappa\ge4$. For $2<\kappa<4$, the spectral bound is $f\le f_{\rm c}=(4-\kappa)^2/(3\kappa^2)$ \citep[][Theorem~6.12]{Santos27}, which is the Gascheau--Routh value $1/27$ at $\kappa=3$. At $3f\kappa^2=(4-\kappa)^2$ with $\kappa<4$, two nonzero frequencies coincide and linear stability is lost (Corollary~\ref{cor:equal}). The bound decreases as the stiffness increases: the faster the force falls off with distance, the more the mass must be concentrated in one body.

The two-term laws $g=r^{-1}+\beta r^{-b}$ of Table~\ref{tab:laws}, with $\beta>0$ and a common coefficient for the three pairs, show how this bound depends on the size of the triangle. For $b=2$, this is the potential of Manev. For $b=3$, it is a potential of Schwarzschild type \citep{AP}, and it is also the law of Eq.~(\ref{eq:oblatepair}) for three identical oblate bodies, with $\beta=2C$. In both cases $\psi$ decreases strictly, so that the rotation rate fixes the side length $d$, and the second term changes stability through the dependence of $\kappa$ on $d$. In length units such that $\beta=1$, Eq.~(\ref{eq:kappa}) gives
\begin{align}
 f_{\rm c}^{(2)}(d)&=\frac{d^2}{3(3d+8)^2}, &&d>0,\nonumber\\
 f_{\rm c}^{(3)}(d)&=\frac{(d^2-3)^2}{27(d^2+5)^2}, &&d>\sqrt3.
 \label{eq:uniformfc}
\end{align}
These thresholds specialize the two-power result of \citet[][Eq.~33]{Santoprete}.

Figure~\ref{fig:fc} shows the bound as a function of the stiffness (left panel) and the two thresholds of Eq.~(\ref{eq:uniformfc}) as functions of the side (right panel). Both thresholds approach the Newtonian limit $1/27$ at large separations, where the second term is negligible, and decrease as the triangle shrinks, so that a compact triangle tolerates less mass in its two lighter bodies than a wide one. For $b=2$, the stiffness stays below 4, and the threshold is positive at every size. For $b=3$, the second term is strong enough at $d\le\sqrt3$ to exclude spectral stability for every mass triple. A second term of Schwarzschild type therefore sets a smallest size, $\sqrt{3\beta}$ in general units, below which no triangle is stable, whereas one of Manev type only lowers the admissible mass parameter.

The original law of Manev is a two-body law whose coefficient is proportional to the sum of the two masses. Applied to each pair of three unequal masses, it makes the sides unequal. With coefficients normalized to the common law for three equal masses, the scalene triangle tolerates less mass in its two lighter bodies than the equilateral triangle of the common law at the same rotation rate, at all the sizes computed (Appendix~\ref{sec:manev}, Fig.~\ref{fig:manev}).

\subsection{Forces with two equilibrium distances}\label{sec:nonmonotone}
The attractive two-term laws above have a $\psi$ that decreases with distance, so each side has a single equilibrium length. This is no longer so when the second term repels. For $g=r^{-1}-r^{-b}$ with $b=2,3$, the laws of Manev and Schwarzschild type with a repulsive second term, $\psi$ rises to a maximum and then decreases in its positive domain, as it does for the Lennard-Jones law. At $0<\psis<\psi_{\max}$, we can choose either of two side lengths $d_1<d_2$ on each side. This gives two equilateral and up to two isosceles configurations (Appendix~\ref{app:lj}). On the shorter length, $\psi$ increases, so its stiffness is negative, and these laws can therefore yield the energy minima of Proposition~\ref{prop:energy}, in which the energy alone confines the triangle. The equilateral triangle with three short sides is such a minimum for all masses. Among the isosceles triangles with equal masses, only those with two short legs have a linearly stable interval for these two laws, as energy minima, whereas for the Lennard-Jones law only those with two long legs do, as rotation-stabilized saddles (Appendix~\ref{app:lj}, Fig.~\ref{fig:lj}).

\section{Discussion}
\label{sec:discussion}

In this work, we have shown how to decide whether a perturbation of a rotating triangle of three finite masses stays bounded when each pair interacts through its own central force. For a given triangle we need only the mass fractions, the angles, and one stiffness per side. These quantities determine the coefficients of a cubic for the three internal motions. Four inequalities on the cubic exclude exponential growth. All internal perturbations stay bounded if and only if the inequalities are strict or all three stiffnesses vanish.

The force laws thus enter only through their strengths, which fix the triangle by Eq.~(\ref{eq:introcc}), and through their slopes, which fix its response by Eq.~(\ref{eq:introkappa}): a displacement along one side probes the local slope of the force, and the angles determine how it projects onto the other sides. Rotating triangles with the same mass fractions, angles and stiffnesses therefore oscillate at the same frequencies and, when unstable, grow at the same rates in units of the rotation rate, whatever the force laws that produce them. Two such systems need not stay equivalent as the rotation rate changes, because their separations then sample different slopes.

Moreover, we have shown that the signs of the slopes tell us how the triangle can sustain bounded oscillations. With no vanishing stiffness and at most one positive, $c_0>0$ gives a reduced-energy minimum, so that changing the shape at fixed angular momentum raises the energy, and $c_0<0$ gives a growing real mode. With three positive stiffnesses, as for gravitating bodies, a linearly stable triangle has an energy saddle and one negative-energy mode. The Coriolis force keeps linear perturbations bounded, but the energy test leaves nonlinear stability open.

Radiation pressure and oblateness leave the three stiffnesses positive, so that a linearly stable triangle is an energy saddle in either model, and making any one body oblate lowers the Newtonian threshold to first order (Sect.~\ref{sec:oblate}). Under a common law of Manev or Schwarzschild type, the stability boundary depends on the size of the triangle, and for the Schwarzschild-type law no equilateral triangle is linearly stable below a minimum size (Sect.~\ref{sec:uniform}). Laws with a repulsive term can change even the sign of a stiffness, and they then admit triangles that minimize the energy at fixed angular momentum (Sect.~\ref{sec:nonmonotone} and Appendix~\ref{app:lj}). The laws of Manev and Schwarzschild type are classical models. The first post-Newtonian equations of three bodies are not a sum of central pair forces \citep{Yamada15,Yamada17}, so our criterion does not replace a relativistic analysis of stability.

In the examples that motivated this work, a Trojan asteroid or a small companion of Tethys or Dione is much less massive than either primary and is usually treated as a massless particle. That calculation leaves out the radial oscillation of the binary. If its frequency and the two particle frequencies are nonzero and distinct in the limit, the triangle is linearly stable for all sufficiently small $m_3>0$. If instead the binary shares one of the two distinct nonzero particle frequencies and both forces on the particle have positive stiffness, then at fixed primary masses, angles, and stiffnesses a sufficiently small mass gives exponential growth at the slow resonance, at a rate proportional to $\sqrt{m_3/(m_1+m_2)}$ in units of $\omega$, and preserves linear stability at the fast one (Corollary~\ref{cor:restricted}(iv)). In the quadrupole model, only the fast resonance is accessible to disjoint homogeneous oblate spheroids (Sect.~\ref{sec:resonance}).

Several questions remain open. In particular:
\begin{itemize}
\item \emph{Dissipation.} A negative-energy mode can grow as it loses energy. Since inertial drag can supply energy in the rotating frame, predicting which mode grows requires evaluating the power of the drag along each oscillation (Sect.~\ref{sec:energy}).
\item \emph{Spin dynamics.} The planar minimum of Appendix~\ref{app:prolate} admits an unstable vertical mode even with fixed spin axes. Testing how a tilt affects this mode requires evolving the spins together with the orbits.
\item \emph{Nonlinear stability.} For rotation-stabilized triangles the energy has a saddle, and the results beyond the linear analysis quoted in Sect.~\ref{sec:energy} concern the Newtonian triangle only. A normal-form analysis for other laws would involve the third and fourth derivatives of the pair laws, and hence quantities beyond the stiffnesses.
\item \emph{Fast resonances.} In the example of Sect.~\ref{sec:resonance}, one primary is spherical. When both primaries are oblate, for which mass ratios and quadrupole strengths can the binary resonate with the fast particle mode while the spheroids remain disjoint?
\end{itemize}

For the bodies of the Solar System considered here, the classical criterion remains adequate. At the separations of Tethys and Dione the oblateness of Saturn shifts the critical mass fraction by less than one percent, and the triangle of the Sun, Jupiter, and Hektor lies far from a threshold that oblateness barely moves (Sect.~\ref{sec:solar}). Radiation pressure, by contrast, can change the angles of the triangle by a large amount, and it can destroy or restore linear stability, depending on the mass fraction of the smaller primary and on the angle at the particle (Sect.~\ref{sec:pairG}). This statement concerns the conservative part of the radiation force. Its velocity-dependent part, the Poynting-Robertson drag, makes the triangular points unstable on a time scale that is long compared with the orbital period \citep{Schuerman80}.

\section*{Data availability}
The \href{https://github.com/alejandroc137/triangle-stability}{GitHub repository} contains a Python notebook that produces the numerical examples and all figures. It also contains the exported values, the checks on the stability intervals in Sect.~\ref{sec:nonmonotone} and Appendix~\ref{app:lj}, and the discriminant calculation at the slow resonance in Sect.~\ref{sec:resonance}. An interactive web application in the same repository applies the stability criterion to masses, triangles, and pair laws chosen by the user, and integrates the planar equations of motion to show how the triangle responds to a small perturbation.

\begin{acknowledgements}
We thank Julian Jimenez-C\'ardenas for several discussions during the initial phase of this project. This work began more than a decade ago, when we attempted to obtain the characteristic polynomial of the full $6\times6$ linearization by direct symbolic calculation and could not simplify it for non-equilateral triangles. Anthropic's Claude (Fable 5.1) made it possible to complete the work: under our direction it assisted with the reduction of that determinant to a closed-form cubic, on which the rest of the paper relies. Anthropic's Claude (Fable 5.1 and Opus 5.5) and OpenAI Codex (GPT-6.2) assisted with numerical implementation, manuscript drafting and revision, verification of equations, and numerical and symbolic checks. The authors reviewed all of the output of these tools and take full responsibility for the content.
\end{acknowledgements}

\bibliographystyle{aa}
\bibliography{references}

\begin{thebibliography}{35}
\expandafter\ifx\csname natexlab\endcsname\relax\def\natexlab#1{#1}\fi

\bibitem[{Alfaro \& P{\'e}rez-Chavela(2008)}]{AlfaroPC}
Alfaro, F. \& P{\'e}rez-Chavela, E. 2008, J. Differ. Equ., 245, 1923

\bibitem[{Arredondo(2018)}]{Arredondo14}
Arredondo, J.~A. 2018, Adv. Space Res., 61, 111

\bibitem[{Arredondo {et~al.}(2012)Arredondo, Guo, Stoica, \&
  Tamayo}]{Arredondo12}
Arredondo, J.~A., Guo, J., Stoica, C., \& Tamayo, C. 2012, \apss, 341, 315

\bibitem[{Arredondo \& P{\'e}rez-Chavela(2013)}]{AP}
Arredondo, J.~A. \& P{\'e}rez-Chavela, E. 2013, Qual. Theory Dyn. Syst., 12,
  183

\bibitem[{Burgos-Garc{\'\i}a {et~al.}(2020)Burgos-Garc{\'\i}a, Celletti, Gales,
  Gidea, \& Lam}]{Burgos20}
Burgos-Garc{\'\i}a, J., Celletti, A., Gales, C., Gidea, M., \& Lam, W.-T. 2020,
  J. Nonlinear Sci., 30, 2925

\bibitem[{Chernikov(1970)}]{Chernikov70}
Chernikov, {\relax Yu}.~A. 1970, \sovast, 14, 176

\bibitem[{Corbera {et~al.}(2004)Corbera, Llibre, \& P{\'e}rez-Chavela}]{CLP}
Corbera, M., Llibre, J., \& P{\'e}rez-Chavela, E. 2004, Celest. Mech. Dyn.
  Astron., 89, 235

\bibitem[{Diacu {et~al.}(1995)Diacu, Mingarelli, Mioc, \& Stoica}]{Diacu}
Diacu, F.~N., Mingarelli, A., Mioc, V., \& Stoica, C. 1995, in World Sci. Ser.
  Appl. Anal., Vol.~4, Dynamical Systems and Applications, ed. R.~P. Agarwal
  (Singapore: World Scientific), 213--227

\bibitem[{Emery {et~al.}(2015)Emery, Marzari, Morbidelli, French, \&
  Grav}]{Emery15}
Emery, J.~P., Marzari, F., Morbidelli, A., French, L.~M., \& Grav, T. 2015, in
  Asteroids IV, ed. P.~Michel, F.~E. DeMeo, \& W.~F. Bottke (University of
  Arizona Press)

\bibitem[{Gascheau(1843)}]{Gascheau}
Gascheau, G. 1843, C. R. Acad. Sci. Paris, 16, 393

\bibitem[{Hern{\'a}ndez-Gardu{\~n}o \& Stoica(2015)}]{Hernandez15}
Hern{\'a}ndez-Gardu{\~n}o, A. \& Stoica, C. 2015, SIAM J. Appl. Dyn. Syst., 14,
  221

\bibitem[{Hu {et~al.}(2014)Hu, Long, \& Sun}]{Hu14}
Hu, X., Long, Y., \& Sun, S. 2014, Arch. Ration. Mech. Anal., 213, 993

\bibitem[{Jacobson(2022)}]{Jacobson22}
Jacobson, R.~A. 2022, \aj, 164, 199

\bibitem[{Jones(1924)}]{Jones}
Jones, J.~E. 1924, Proc. R. Soc. London, Ser. A, 106, 463

\bibitem[{Krechetnikov \& Marsden(2007)}]{KM07}
Krechetnikov, R. \& Marsden, J.~E. 2007, Rev. Mod. Phys., 79, 519

\bibitem[{Maneff(1930)}]{Maneff}
Maneff, G. 1930, C. R. Acad. Sci. Paris, 190, 1374

\bibitem[{Meyer \& Offin(2017)}]{MeyerOffin17}
Meyer, K.~R. \& Offin, D.~C. 2017, Applied Mathematical Sciences, Vol.~90,
  {Introduction to Hamiltonian Dynamical Systems and the {$N$}-Body Problem},
  3rd edn. (Cham: Springer)

\bibitem[{Moeckel(1994)}]{Moeckel94}
Moeckel, R. 1994, J. Dyn. Differ. Equ., 6, 37

\bibitem[{Moeckel(1995)}]{Moeckel92}
Moeckel, R. 1995, in IMA Vol. Math. Appl., Vol.~63, Hamiltonian Dynamical
  Systems: History, Theory, and Applications, ed. H.~S. Dumas, K.~R. Meyer, \&
  D.~S. Schmidt (New York: Springer), 291--317

\bibitem[{Murray(1994)}]{Murray94}
Murray, C.~D. 1994, \icarus, 112, 465

\bibitem[{Oberti \& Vienne(2003)}]{Oberti03}
Oberti, P. \& Vienne, A. 2003, \aap, 397, 353

\bibitem[{Patrick(1992)}]{Patrick}
Patrick, G.~W. 1992, J. Geom. Phys., 9, 111

\bibitem[{Routh(1875)}]{Routh}
Routh, E.~J. 1875, Proc. London Math. Soc., 6, 86

\bibitem[{Santoprete(2006)}]{Santoprete}
Santoprete, M. 2006, Celest. Mech. Dyn. Astron., 94, 17

\bibitem[{Santos(2027)}]{Santos27}
Santos, P.~G. 2027, Physica D, 500, 135527

\bibitem[{Schmah \& Stoica(2006)}]{Schmah06}
Schmah, T. \& Stoica, C. 2006, J. Phys. A, 39, 14405

\bibitem[{Schuerman(1980)}]{Schuerman80}
Schuerman, D.~W. 1980, \apj, 238, 337

\bibitem[{Simmons {et~al.}(1985)Simmons, McDonald, \& Brown}]{Simmons85}
Simmons, J.~F.~L., McDonald, A.~J.~C., \& Brown, J.~C. 1985, Celest. Mech., 35,
  145

\bibitem[{Simo {et~al.}(1991)Simo, Lewis, \& Marsden}]{SLM}
Simo, J.~C., Lewis, D., \& Marsden, J.~E. 1991, Arch. Ration. Mech. Anal., 115,
  15

\bibitem[{Subbarao \& Sharma(1975)}]{Subbarao75}
Subbarao, P.~V. \& Sharma, R.~K. 1975, \aap, 43, 381

\bibitem[{Tkhai(1996)}]{Tkhai96}
Tkhai, V.~N. 1996, J. Appl. Math. Mech., 60, 349

\bibitem[{Yamada \& Tsuchiya(2017)}]{Yamada17}
Yamada, K. \& Tsuchiya, T. 2017, Celest. Mech. Dyn. Astron., 129, 487

\bibitem[{Yamada {et~al.}(2015)Yamada, Tsuchiya, \& Asada}]{Yamada15}
Yamada, K., Tsuchiya, T., \& Asada, H. 2015, \prd, 91, 124016

\bibitem[{Yu(2019)}]{Yu19}
Yu, X. 2019, arXiv e-prints, arXiv:1911.12269

\bibitem[{Zhou \& Long(2015)}]{ZhouLong}
Zhou, Q. \& Long, Y. 2015, J. Differ. Equ., 258, 3851

\end{thebibliography}
\begin{appendix}
\appstatements
\nolinenumbers
\section{Derivation of the cubic}\label{app:cubic}

The proof of Theorem~\ref{thm:main} rests on the fact that each pair force depends on a single side length. The stiffnesses then enter the linearization through three directions only, one per side, and the determinant of the $6\times6$ matrix $\mL(\nu)$ of Eq.~(\ref{eq:L}) reduces to that of a $3\times3$ matrix.

For positions $\vx_k$ at equilibrium, let $\vv_k=\vx_{k+2}-\vx_{k+1}$ and $\vu_k=\vv_k/r_k$, so that the three $\vv_k$ follow the sides head to tail. In the standard basis of $\R^3$, the vector $\vb_k=\ve_{k+2}-\ve_{k+1}$ selects that pair, and $\vv_k=(\vb_k\T\otimes\mI_2)\vx_*$. A displacement $\delta\vx$ changes $r_k$ to first order by $\vw_k\T\delta\vx$, where $\vw_k=\vb_k\otimes\vu_k$. We collect the three directions in $\mW=[\vw_1\ \vw_2\ \vw_3]$ and their weights in $\mLam=\diag(M_1\kappa_1,M_2\kappa_2,M_3\kappa_3)$, with $M_k=m_{k+1}m_{k+2}$, and we write $\mD=\diag(m_1,m_2,m_3)$.

A common translation leaves all three lengths fixed. The $6\times2$ matrices $\vone=(1,1,1)\T\otimes\mI_2$ and $\vm=(m_1,m_2,m_3)\T\otimes\mI_2$ satisfy $\mM^{-1}\vm=\vone$ and $\vone\T\vm=\mu\,\mI_2$. With these identities the displacements split into the translations $\sZ=\{\vone\va:\va\in\R^2\}$ and those that keep the center of mass fixed, $\sZ^\perp=\{\delta\vx:\vm\T\delta\vx=0\}$. The sum $\R^6=\sZ\oplus\sZ^\perp$ is orthogonal in the mass inner product $\delta\vx\T\mM\,\delta\vx'$.

\begin{lemma}[Hessian of a pair term]\label{lem:hessian}
Let $g$ be a smooth function on $(0,\infty)$, $\vv\in\R^2$ with $r=|\vv|>0$, $\vu=\vv/r$, and $\psi=-g'(r)/r$. The matrix of second derivatives of $\vv\mapsto g(|\vv|)$ is $[g''(r)+\psi]\,\vu\vu\T-\psi\,\mI_2$. If $\psi\ne0$ and $\kappa=1+g''(r)/\psi$, this is $\psi\,(\kappa\,\vu\vu\T-\mI_2)$.
\end{lemma}

\begin{proof}
The gradient is $g'(r)\,\vu$, and the matrix of derivatives of $\vu$ is $(\mI_2-\vu\vu\T)/r$. The second derivatives are therefore $g''(r)\,\vu\vu\T+[g'(r)/r]\,(\mI_2-\vu\vu\T)$.
\end{proof}

\begin{lemma}[structure of $\mC$]\label{lem:C}
At a noncollinear relative equilibrium,
\begin{equation}\label{eq:Cstruct}
\mC=-\mI+\frac1\mu\,\vone\vm\T+\mK_0,\qquad
\mK_0=\frac1\mu\,\mM^{-1}\mW\mLam\mW\T .
\end{equation}

(i) The subspaces $\sZ$ and $\sZ^\perp$ are invariant under $\mC$, $\mK_0$, and $\mJ$. On $\sZ$ both $\mC$ and $\mK_0$ vanish, and on $\sZ^\perp$ one has $\mC=\mK_0-\mI$.

(ii) The rotation $\mJ\vx_*$ is a nonzero vector of $\sZ^\perp$, and $\mK_0\mJ\vx_*=0$.

(iii) The rank of $\mW$ is 3, the rank of $\mK_0$ is the number $n_\kappa$ of nonzero stiffnesses, and $\dim(\ker\mK_0\cap\sZ^\perp)=4-n_\kappa$. If all $\kappa_k\ne0$, then $\ker\mK_0\cap\sZ^\perp=\R\,\mJ\vx_*$.
\end{lemma}

\begin{proof}
Pair $k$ contributes $M_k\,\vb_k\vb_k\T\otimes\mH_k$ to $\Hess U$, where $\mH_k$ is the Hessian of $g_k(|\vv_k|)$ in $\vv_k$ (Lemma~\ref{lem:hessian}). Since $\psi_k(r_k)=\psis=\omega^2/\mu$ by Eq.~(\ref{eq:cc}), $\mH_k=\psis(\kappa_k\vu_k\vu_k\T-\mI_2)$, and $\vb_k\vb_k\T\otimes\vu_k\vu_k\T=\vw_k\vw_k\T$ gives
\begin{equation*}
\Hess U(\vx_*)=\frac{\omega^2}{\mu}\Big[\mW\mLam\mW\T-\sum_kM_k\,\vb_k\vb_k\T\otimes\mI_2\Big].
\end{equation*}
The $3\times3$ matrix $\sum_kM_k\vb_k\vb_k\T$ has the diagonal entries $m_i(\mu-m_i)$ and the off-diagonal entries $-m_im_j$. Its Kronecker product with $\mI_2$ is therefore $\mu\mM-\vm\vm\T$, and multiplication by $\omega^{-2}\mM^{-1}$ gives Eq.~(\ref{eq:Cstruct}).

(i) The components of $\vb_k$ add up to zero, so that $\mW\T\vone=0$. Hence $\mK_0$ vanishes on $\sZ$, and $\mC\vone\va=-\vone\va+\mu^{-1}\vone(\mu\va)=0$. Since $\vm\T\mM^{-1}\mW=\vone\T\mW=0$, the range of $\mK_0$ lies in $\sZ^\perp$, where $\vone\vm\T$ vanishes and $\mC=\mK_0-\mI$. The relations $\mJ\vone=\vone\mj$ and $\vm\T\mJ=\mj\vm\T$ give the invariance under $\mJ$.

(ii) By antisymmetry of $\mj$, $\vw_k\T\mJ\vx_*=\vu_k\T\mj\vv_k=r_k\vu_k\T\mj\vu_k=0$, so that $\mW\T\mJ\vx_*=0$. The center of mass of $\vx_*$ is at the origin, hence $\vm\T\mJ\vx_*=\mj\vm\T\vx_*=0$.

(iii) If $\sum_k\gamma_k\vw_k=0$, the block of body 1 reads $\gamma_2\vu_2-\gamma_3\vu_3=0$. The vectors $\vu_2$ and $\vu_3$ are linearly independent for a triangle, so that $\gamma_2=\gamma_3=0$ and then $\gamma_1=0$. Since $\mM^{-1}\mW$ is injective and $\mW\T$ is surjective, the rank of $\mK_0$ is that of $\mLam$. Because $\sZ\subset\ker\mK_0$, the kernel of $\mK_0$ is the sum of $\sZ$ and $\ker\mK_0\cap\sZ^\perp$, which leaves dimension $6-n_\kappa-2$ for the second summand. For $n_\kappa=3$ it is a line, and it contains $\mJ\vx_*$ by (ii).
\end{proof}

\begin{proof}[of Theorem~\ref{thm:main}]
Write $z=\nu^2$. All identities below are polynomial in $\nu$, so they hold also where intermediate matrices are singular, and any of the $\kappa_k$ may vanish.

\emph{Step 1: translations.} By Lemma~\ref{lem:C}(i), the matrix $\mL(\nu)=\mC+(1-z)\,\mI+2\nu\mJ$ of Eq.~(\ref{eq:L}) preserves $\sZ$ and $\sZ^\perp$. On $\sZ$, in the coordinate $\va$, it is $(1-z)\,\mI_2+2\nu\mj$, with the determinant $(1-z)^2+4\nu^2=(1+z)^2$. On $\sZ^\perp$ it coincides with $\mL'(\nu)=\mK_0-z\mI+2\nu\mJ$. Hence $\det\mL=(1+z)^2\,G_4$, where $G_4$ is the determinant of the restriction of $\mL'$ to $\sZ^\perp$.

\emph{Step 2: extension to $\R^6$.} The matrix $\mL'$ acts on all of $\R^6$ and also preserves $\sZ$, where it is $-z\mI_2+2\nu\mj$ because $\mK_0$ vanishes there. The determinant of this block is $z^2+4\nu^2=z(z+4)\equiv\tau$, so that $\det\mL'=\tau\,G_4$.

\emph{Step 3: a $3\times3$ determinant.} Let $\mN=-z\mI+2\nu\mJ$, so that $\mL'=\mN+\mK_0$. Since $\mJ^2=-\mI$, we have $\mN\,(z\mI+2\nu\mJ)=-\tau\,\mI$ and $\det\mN=\tau^3$. For $\tau\ne0$ the matrix $\mN$ is invertible, and the identity $\det(\mI_6+\mA\mB)=\det(\mI_3+\mB\mA)$ with $\mA=\mu^{-1}\mN^{-1}\mM^{-1}\mW$ and $\mB=\mLam\mW\T$ gives
\begin{equation}\label{eq:X}
\begin{aligned}
\det\mL'&=\tau^3\det(\mI_3-\tau^{-1}\mX)=\det(\tau\,\mI_3-\mX),\\
\mX&=\mu^{-1}\mLam\,\mW\T(z\mI+2\nu\mJ)\,\mM^{-1}\mW .
\end{aligned}
\end{equation}
The outer determinants in Eq.~(\ref{eq:X}) are polynomials in $\nu$, so their equality extends to $\tau=0$.

\emph{Step 4: the entries of $\mX$.} Since $\mM^{-1}\vw_l=\mD^{-1}\vb_l\otimes\vu_l$, the entry $(k,l)$ of $\mW\T(z\mI+2\nu\mJ)\mM^{-1}\mW$ is the product of $\vb_k\T\mD^{-1}\vb_l$ and $\vu_k\T(z\mI_2+2\nu\mj)\vu_l$. The first factor is $\mu_k/M_k$ for $l=k$, $-1/m_{k+2}$ for $l=k+1$, and $-1/m_{k+1}$ for $l=k+2$. For the second factor, let the bodies be labeled counterclockwise, as in Fig.~\ref{fig:notation}. The vector $\vu_k$ ends at body $k+2$, where $\vu_{k+1}$ starts, and the path turns left there by the exterior angle $\pi-A_{k+2}$. Hence $\vu_k\cdot\vu_{k+1}=-\cos A_{k+2}$ and $\vu_k\T\mj\vu_{k+1}=\sin A_{k+2}$, and with the index $k+2$ in place of $k$ also $\vu_k\cdot\vu_{k+2}=-\cos A_{k+1}$ and, by the antisymmetry of $\mj$, $\vu_k\T\mj\vu_{k+2}=-\sin A_{k+1}$. With $\Gamma_j^\pm=z\cos A_j\pm2\nu\sin A_j$, the entry $(k,l)$ is $Y_{kl}/M_k$ and
\begin{equation}\label{eq:Y}
\mu\,\mX=\diag(\kappa_1,\kappa_2,\kappa_3)\,\mY,\quad
\mY=\begin{pmatrix}\mu_1z&m_2\Gamma_3^-&m_3\Gamma_2^+\\ m_1\Gamma_3^+&\mu_2z&m_3\Gamma_1^-\\ m_1\Gamma_2^-&m_2\Gamma_1^+&\mu_3z\end{pmatrix}.
\end{equation}
If the bodies are labeled clockwise, $\vu_k\T\mj\vu_{k+1}=-\sin A_{k+2}$, which exchanges $\Gamma_j^+$ and $\Gamma_j^-$ and thus replaces $\nu$ by $-\nu$. The result of Step~6 contains $\nu$ only through $z$ and is the same for both orientations.

\emph{Step 5: the invariants of $\mX$.} With $\Sigma_2$ the sum of the principal $2\times2$ minors of $\mX$, $\det(\tau\mI_3-\mX)=\tau^3-(\tr\mX)\,\tau^2+\Sigma_2\,\tau-\det\mX$. The trace is $\tr\mX=2\bar\kappa z$ by Eq.~(\ref{eq:kbar}). For the minors we use $\Gamma_j^+\Gamma_j^-=z^2\cos^2A_j-4\nu^2\sin^2A_j=z^2-\tau\sin^2A_j$. If $\{k,l,j\}=\{1,2,3\}$, then $Y_{kl}Y_{lk}=m_km_l\,\Gamma_j^+\Gamma_j^-$ and $\mu_k\mu_l-m_km_l=\mu m_j$, so that the principal minor of $\mY$ on the rows $k$ and $l$ is $\mu_k\mu_lz^2-m_km_l(z^2-\tau\sin^2A_j)=\mu m_jz^2+\sigma_j\tau$. By Eq.~(\ref{eq:Y}) the corresponding minor of $\mX$ is $\kappa_k\kappa_l/\mu^2$ times this minor. Summing with Eqs.~(\ref{eq:kbar}) and (\ref{eq:Eb}) gives $\Sigma_2=z^2E_m+\tau E_\sigma$. The six products in the determinant of $\mY$ add up to
\begin{equation}\label{eq:detY}
\begin{aligned}
\det\mY={}&\mu_1\mu_2\mu_3\,z^3+m_1m_2m_3\Big(\prod_j\Gamma_j^-+\prod_j\Gamma_j^+\Big)\\
&-z\sum_k\mu_kM_k\,(z^2-\tau\sin^2A_k).
\end{aligned}
\end{equation}
The two triple products are evaluated with two identities for the angles of a triangle, in which $\Pi=\cos A_1\cos A_2\cos A_3$,
\begin{equation}\label{eq:trig}
\begin{aligned}
&\sum_k\cos A_k\sin A_{k+1}\sin A_{k+2}=1+\Pi,\\
&\sum_k\sin^2A_k=2+2\,\Pi .
\end{aligned}
\end{equation}
The first follows by expanding $\cos(A_1+A_2+A_3)=-1$, and the second is the classical identity $\sum_k\cos^2A_k=1-2\,\Pi$. In $\prod_j\Gamma_j^-+\prod_j\Gamma_j^+$ the terms of odd degree in $\nu$ cancel and the others double, so that the first identity and $\nu^2=z$ give
\begin{equation*}
\prod_j\Gamma_j^-+\prod_j\Gamma_j^+=2z^3\,\Pi+8z\nu^2(1+\Pi)=2z^2\,[(z+4)\,\Pi+4].
\end{equation*}
Because $\mu_1\mu_2\mu_3=\sum_k\mu_kM_k+2m_1m_2m_3$, the terms $z^3\sum_k\mu_kM_k$ cancel in Eq.~(\ref{eq:detY}), which leaves $2m_1m_2m_3(1+\Pi)\,z^2(z+4)+z\tau\sum_k\mu_k\sigma_k$. By the second identity and by $m_1m_2m_3\sin^2A_k+\mu_k\sigma_k=(m_k+\mu_k)\,\sigma_k=\mu\sigma_k$, this is $\det\mY=z^2(z+4)\,\mu W$. Hence $\det\mX=\mu^{-3}\kappa_1\kappa_2\kappa_3\det\mY=z^2(z+4)\,E_W$.

\emph{Step 6: assembly.} Since $\tau=z(z+4)$, the four terms of the expansion of Step~5 share the factor $z^2(z+4)$, and $\det(\tau\mI_3-\mX)=z^2(z+4)\,P_3(z)$ with
\begin{equation}\label{eq:P3form}
\begin{aligned}
P_3(z)={}&z(z+4)^2-2\bar\kappa\,z(z+4)\\
&+E_m\,z+E_\sigma\,(z+4)-E_W .
\end{aligned}
\end{equation}
By Step~2, $\tau G_4=\tau zP_3$ as polynomials, hence $G_4=zP_3$, and Step~1 gives $\det\mL(\nu)=z\,(z+1)^2P_3(z)$. The expansion of Eq.~(\ref{eq:P3form}) in powers of $z$ has the coefficients of Eq.~(\ref{eq:c0}).

\emph{Eigenvalues.} The characteristic polynomial $\omega^{12}\det\mL(\lambda/\omega)$ of the linearized equations (Sect.~\ref{sec:criterion}, Appendix~\ref{app:linear}) is $\lambda^2(\lambda^2+\omega^2)^2\prod_s(\lambda^2-\omega^2z_s)$, which gives the twelve eigenvalues. The eigenvalue $0$ is exactly double if and only if $P_3(0)=c_0\ne0$, and $\pm\ii\omega$ are exactly double if and only if $P_3(-1)\ne0$. For $\kappa_1=\kappa_2=\kappa_3=3$, Eqs.~(\ref{eq:kbar})--(\ref{eq:Eb}) give $c_2=2$, $c_1=1+9W/\mu^2$, and $c_0=9W/\mu^2$. Then $P_3(-1)=-1+c_2-c_1+c_0=0$ and $P_3'(-1)=3-2c_2+c_1=9W/\mu^2>0$, so that $z=-1$ is a simple root of $P_3$ and $\pm\ii\omega$ are triple. For any stiffnesses the translation modes carry a Jordan block at each sign. On the translations $\delta\vx=\vone\va(t)$, where $\mC=0$, the linearized equations $\delta\ddot\vx-2\omega\mJ\,\delta\dot\vx-\omega^2(\mC+\mI)\,\delta\vx=0$ read $(\dd/\dd t-\omega\mj)^2\va=0$. Their solutions $\ee^{\omega\mj t}(\va_1+\va_2t)$ grow linearly in time unless $\va_2=0$, so that each of $\pm\ii\omega$ has a Jordan block of size two.
\end{proof}

\section{Reduction and linear stability}\label{app:linear}

The cubic of Appendix~\ref{app:cubic} gives the eigenvalues of the internal motions, but not their eigenvectors, on which boundedness at a repeated root depends. Here we remove the translations and the rotation (Lemma~\ref{lem:split}), show that each eigenvalue of a repeated negative root has a single eigenvector when at most one stiffness vanishes (Lemma~\ref{lem:jordan}), and prove Theorem~\ref{thm:criterion}(ii) and Corollary~\ref{cor:restricted}. At $(\vx_*,\vy_*)$ the perturbation $\vxi=(\delta\vx,\delta\vy)$ obeys $\dot\vxi=\mS\vxi$, where
\begin{equation}\label{eq:S}
\mS=\begin{pmatrix}\omega\mJ&\mM^{-1}\\ \Hess U&\omega\mJ\end{pmatrix}=\JJ\,\Hess H,\qquad
\JJ=\begin{pmatrix}0&\mI\\ -\mI&0\end{pmatrix}.
\end{equation}
Eliminating momentum from $\mS\vxi=\lambda\vxi$ gives the equivalent conditions $\delta\vy=\mM(\lambda-\omega\mJ)\,\delta\vx$ and $\mL(\lambda/\omega)\,\delta\vx=0$. Since $\lambda-\omega\mJ$ commutes with $\mM^{-1}$, $\det(\lambda\mI-\mS)=\det[(\lambda-\omega\mJ)^2-\mM^{-1}\Hess U]=\omega^{12}\det\mL(\lambda/\omega)$. The reduction is organized by the symplectic bracket of $\vxi$ and $\vzeta=(\delta\vx',\delta\vy')$, which is $[\vxi,\vzeta]=\vxi\T\JJ^{-1}\vzeta=\delta\vy\cdot\delta\vx'-\delta\vx\cdot\delta\vy'$. Because $\Hess H$ is symmetric and $\JJ\T\JJ^{-1}=-\mI$,
\begin{equation}\label{eq:skew}
[\mS\vxi,\vzeta]=-\vxi\T\Hess H\,\vzeta=-[\vxi,\mS\vzeta].
\end{equation}
By Eq.~(\ref{eq:skew}), an invariant subspace $\sF$ has an invariant symplectic orthogonal $\sF^{[\perp]}=\{\vxi:[\vxi,\sF]=0\}$. For the complex bilinear extension of the bracket, generalized eigenspaces $\sG_\lambda,\sG_{\lambda'}$ are orthogonal if $\lambda+\lambda'\ne0$. Indeed, $(\mS-\lambda')^{12}$ annihilates $\sG_{\lambda'}$, so that Eq.~(\ref{eq:skew}) gives $[(\mS+\lambda')^{12}\vxi,\vzeta]=[\vxi,(\mS-\lambda')^{12}\vzeta]=0$ for $\vzeta\in\sG_{\lambda'}$, and $\mS+\lambda'$ is invertible on $\sG_\lambda$ (cf.\ \citealt[][Lemma~2.3.1]{MeyerOffin17}, for eigenvectors).

Let $\sT=\{(\vone\va_1,\vm\va_2):\va_1,\va_2\in\R^2\}$ denote the center-of-mass subspace, $\vxi_{\rm rot}=(\mJ\vx_*,\mJ\vy_*)$ the rotation vector, and $\sK=\sT^{[\perp]}\cap\vxi_{\rm rot}^{[\perp]}$ the perturbations that are symplectically orthogonal to both. We write $\Lc=-\vy\T\mJ\vx$ for the angular momentum, and $n_\kappa$ for the number of nonzero stiffnesses.

\begin{lemma}[reduction]\label{lem:split}
(i) The subspace $\sT$ is invariant under $\mS$, the bracket is nondegenerate on it, and $\det(\lambda\mI-\mS|_\sT)=(\lambda^2+\omega^2)^2$.

(ii) Its symplectic orthogonal $\sT^{[\perp]}$ is defined by $\vm\T\delta\vx=0$ and $\vone\T\delta\vy=0$. This invariant eight-dimensional space has a nondegenerate bracket and $\det(\lambda\mI-\mS|_{\sT^{[\perp]}})=\omega^8z\,P_3(z)$ with $z=\lambda^2/\omega^2$.

(iii) The kernel of $\mS$ lies in $\sT^{[\perp]}$, contains $\vxi_{\rm rot}$, and has dimension $4-n_\kappa$. At the equilibrium $\dd\Lc(\vxi)=-[\vxi,\vxi_{\rm rot}]$, so that $\sK$ consists of the perturbations with the center of mass at the origin, zero total momentum, and, to first order, unchanged angular momentum. The matrix $\mS$ maps $\sT^{[\perp]}$ into $\sK$. On the six-dimensional quotient $\sV_{\rm red}=\sK/\R\vxi_{\rm rot}$ the bracket is well defined and nondegenerate, the map $\mS_{\rm red}$ induced by $\mS$ satisfies Eq.~(\ref{eq:skew}), and $\det(\lambda\mI-\mS_{\rm red})=\omega^6P_3(\lambda^2/\omega^2)$.

(iv) If $c_0\ne0$, the generalized kernel $\sR$ of $\mS|_{\sT^{[\perp]}}$ is a symplectic plane. Its complement within the centered space, $\sV=(\sT\oplus\sR)^{[\perp]}$, is six-dimensional and invariant, with $\sK=\R\vxi_{\rm rot}\oplus\sV$. Projection identifies $\sV$ with $\sV_{\rm red}$ and preserves the bracket and dynamics.
\end{lemma}

\begin{proof}
(i) Since $\Hess U\,\vone=0$ (Lemma~\ref{lem:C}), Eq.~(\ref{eq:S}) sends the center-of-mass coordinates $(\va_1,\va_2)$ to $(\omega\mj\va_1+\va_2,\omega\mj\va_2)$. The two diagonal blocks give $(\lambda^2+\omega^2)^2$. The bracket is $\mu(\va_2\cdot\va_1'-\va_1\cdot\va_2')$.

(ii) Pairing $\vxi$ with $(\vone\va_1,\vm\va_2)$ gives $(\vone\T\delta\vy)\cdot\va_1-(\vm\T\delta\vx)\cdot\va_2$. Its vanishing for all $\va_1,\va_2$ gives both constraints. Nondegeneracy on $\sT$ gives the symplectic direct sum $\R^{12}=\sT\oplus\sT^{[\perp]}$. Dividing the polynomial of Theorem~\ref{thm:main} by that of $\sT$ gives $\omega^8zP_3(z)$.

(iii) At $\lambda=0$ one has $\delta\vy=-\omega\mM\mJ\delta\vx$. By Lemma~\ref{lem:C}, $\mC+\mI$ equals the identity on $\sZ$ and $\mK_0$ on $\sZ^\perp$. Its nullspace lies in $\sZ^\perp$, has dimension $4-n_\kappa$, and contains $\mJ\vx_*$. The corresponding momenta have zero sum, and for the rotation $\delta\vy=\mJ\vy_*$. Differentiating $\Lc$ gives $\dd\Lc(\vxi)=-[\vxi,\vxi_{\rm rot}]$. Equation~(\ref{eq:skew}) and $\mS\vxi_{\rm rot}=0$ give $\mS\sT^{[\perp]}\subset\sK$. Within $\sT^{[\perp]}$, $\sK$ is the symplectic orthogonal of the rotation line, hence has dimension seven and that line as its radical. The bracket and Eq.~(\ref{eq:skew}) descend to the quotient. The rotation line and $\sT^{[\perp]}/\sK$ each contribute a factor $\lambda$, leaving the stated reduced polynomial.

(iv) By (ii), $c_0\ne0$ gives $\dim\sR=2$. Orthogonality to all nonzero generalized eigenspaces makes the bracket nondegenerate on $\sR$ and gives $\sT^{[\perp]}=\sR\oplus\sV$. In $\sR$ the rotation line is its own symplectic orthogonal, so $\sK=\R\vxi_{\rm rot}\oplus\sV$. Taking the quotient leaves precisely $\sV$ with its bracket and dynamics.
\end{proof}

Lemma~\ref{lem:split} turns the stability properties of Sect.~\ref{sec:linear} into properties of $\mS_{\rm red}$. On $\sV_{\rm red}$, boundedness of all solutions is equivalent to diagonalizability over $\C$ with imaginary eigenvalues. Strong stability requires boundedness also for every sufficiently close map satisfying Eq.~(\ref{eq:skew}). For $c_0\ne0$ both tests apply directly on $\sV$, by Lemma~\ref{lem:split}(iv).

The rotation $\vxi_{\rm rot}$ is a zero eigenvector of $\mS$, and a change of rotation rate supplies the generalized eigenvector that accompanies it. If every $\kappa_k\ne0$, then $\psi_k'(r_k)=-\kappa_k\psis/r_k\ne0$. The implicit function theorem applied to Eq.~(\ref{eq:cc}) gives smooth side lengths at nearby rates. With one side direction fixed, the resulting centered equilibrium curve has tangent $\vxi_\omega$. Differentiating $\nabla H=0$, with $H=\Ec-\omega\Lc$, gives $\Hess H\,\vxi_\omega=(\mJ\vy_*,-\mJ\vx_*)$, hence $\mS\vxi_\omega=-\vxi_{\rm rot}$. By Lemma~\ref{lem:split}(iii), $[\vxi_\omega,\vxi_{\rm rot}]=-\dd\Lc/\dd\omega$ vanishes exactly for $c_0=0$ by Eq.~(\ref{eq:c0L}), derived independently from Eqs.~(\ref{eq:cc}) and (\ref{eq:c0}). The one-dimensional kernel gives one Jordan chain beginning with $\vxi_{\rm rot},-\vxi_\omega$. These vectors span $\sR$ if $c_0\ne0$.

When $c_0=0$ with all $\kappa_k\ne0$, the chain extends beyond these two vectors. By Theorem~\ref{thm:main}, the algebraic multiplicity of the zero eigenvalue of $\mS$ is two more than twice the multiplicity of the zero root of $P_3$, and the one-dimensional kernel makes this the size of its unique Jordan block, namely 4, 6, or 8. In the corresponding chain, $\mS$ maps each vector to the preceding one, the first vector is $\vxi_{\rm rot}$, and all vectors lie in $\sT^{[\perp]}$ since $\mS|_\sT$ is invertible. Every vector of the chain except the last has zero bracket with $\vxi_{\rm rot}$. Indeed, $\vxi_{\rm rot}$ is a power of $\mS$ applied to the last vector, and Eq.~(\ref{eq:skew}) moves this power, up to sign, onto the other vector, which it annihilates. The chain without its first and last vectors therefore lies in $\sK$ and descends to a chain of length 2, 4, or 6 in $\sV_{\rm red}$, the full reduced multiplicity of zero. The reduced motion then grows as a power of time whose degree is one less than this length.

\begin{lemma}[multiple roots carry Jordan blocks]\label{lem:jordan}
Assume that at most one of the stiffnesses vanishes, and let $z_0<0$ be a root of $P_3$. Then each of the eigenvalues $\pm\ii\omega\sqrt{-z_0}$ of $\mS_{\rm red}$ has a single Jordan block, whose size is the multiplicity of $z_0$.
\end{lemma}

\begin{proof}
By conjugation it suffices to consider $\nu_0=\ii\Omega_0$, $\Omega_0=\sqrt{-z_0}$ and $\lambda_0=\omega\nu_0$. In $\sT^{[\perp]}$ the generalized eigenspace for $\lambda_0$ is orthogonal to $\vxi_{\rm rot}$ and projects injectively into the reduced generalized eigenspace. Both have dimension equal to the multiplicity of $z_0$ (Lemma~\ref{lem:split}). Eigenvectors correspond to $\delta\vx\in\sZ^\perp\otimes\C$ in the kernel of $\mL'(\nu_0)=\mK_0-z_0\mI+2\nu_0\mJ$, since $\delta\vy=\mM(\lambda_0-\omega\mJ)\delta\vx$ then has zero sum. It suffices to bound this nullity by one.

\emph{Case $z_0\ne-4$.} Then $\tau_0=z_0(z_0+4)\ne0$ and $\mN=-z_0\mI+2\nu_0\mJ$ is invertible, with $\mN^{-1}=-(z_0\mI+2\nu_0\mJ)/\tau_0$. Since $\mL'=\mN$ on $\sZ$, the kernel of $\mL'$ in $\C^6$ lies in $\sZ^\perp$. Let $\mK_0=\mP\mQ$ with $\mP=\mu^{-1}\mM^{-1}\mW\mLam$ and $\mQ=\mW\T$. The map $\delta\vx\mapsto\mQ\,\delta\vx$ is an isomorphism of $\ker(\mN+\mP\mQ)$ onto $\ker(\mI_3+\mQ\mN^{-1}\mP)$, with the inverse $\vh\mapsto-\mN^{-1}\mP\vh$. Equation~(\ref{eq:Y}) gives $\mI_3+\mQ\mN^{-1}\mP=\mR_0/\tau_0$, where $(\mR_0)_{kk}=\tau_0-\kappa_k\mu_kz_0/\mu$ and $(\mR_0)_{kl}=-M_l\kappa_lY_{kl}/(\mu M_k)$ for $k\ne l$, with $M_k=m_{k+1}m_{k+2}$ as in Appendix~\ref{app:cubic}. Each off-diagonal $Y_{kl}$ is nonzero because $\Gamma_j^\pm=-\Omega_0(\Omega_0\cos A_j\mp2\ii\sin A_j)$ has nonzero imaginary part.

If one stiffness vanishes, label it $\kappa_1$. The first column of $\mR_0$ is $(\tau_0,0,0)\T$ and the entry $(3,2)$ is not zero, so that the rank of $\mR_0$ is at least 2. If every stiffness is nonzero, rank at most one would force all $2\times2$ minors to vanish. In particular, $(\mR_0)_{12}(\mR_0)_{23}(\mR_0)_{31}=(\mR_0)_{13}(\mR_0)_{32}(\mR_0)_{21}$, that is, $\prod_j\Gamma_j^-=\prod_j\Gamma_j^+$. Since $\Gamma_j^-$ is the complex conjugate of $\Gamma_j^+$, the product $\prod_j(\Omega_0\cos A_j-2\ii\sin A_j)$ would be real. Expanding this product and using $\sum_k\sin A_k\cos A_{k+1}\cos A_{k+2}=\prod_k\sin A_k$ from $\sin(A_1+A_2+A_3)=0$ gives imaginary part $2(4-\Omega_0^2)\prod_k\sin A_k\ne0$. Thus $\mR_0$ has rank at least two in either case, as required.

\emph{Case $z_0=-4$.} By Eq.~(\ref{eq:P3form}), $P_3(-4)=-4E_m-E_W$, which is $-4m_k\kappa_{k+1}\kappa_{k+2}/\mu\ne0$ if $\kappa_k$ is the only vanishing stiffness. Hence all $\kappa_k\ne0$ in this case. Now $\nu_0=2\ii$ and $\mL'=\mK_0+4\,(\mI+\ii\mJ)$. Since $(\mI-\ii\mJ)(\mI+\ii\mJ)=0$, a vector $\delta\vx$ in the kernel satisfies $(\mI-\ii\mJ)\,\mK_0\,\delta\vx=0$. Let $\phi_k$ be the polar angle of $\vu_k$, so that $(\mI_2-\ii\mj)\,\vu_k=\ee^{-\ii\phi_k}(1,\ii)\T$ and $\vu_k\T(1,\ii)\T=\ee^{\ii\phi_k}$, and let $\delta r_k=\vw_k\T\delta\vx$. Then $(\mI-\ii\mJ)\,\mK_0\,\delta\vx=\mu^{-1}\sum_kM_k\kappa_k\,\delta r_k\,\ee^{-\ii\phi_k}\,\mD^{-1}\vb_k\otimes(1,\ii)\T$. The only relation among the $\mD^{-1}\vb_k$ is that they sum to zero. Thus $M_k\kappa_k\,\delta r_k\,\ee^{-\ii\phi_k}$ is independent of $k$. All $M_k\kappa_k$ are nonzero, so $\mW\T\delta\vx=(\delta r_1,\delta r_2,\delta r_3)\T$ belongs to one complex line. It remains to show that $\mW\T$ is injective on this centered kernel. If $\mW\T\delta\vx=0$, then $\mK_0\,\delta\vx=0$ and $(\mI+\ii\mJ)\,\delta\vx=0$, so that the block of each body in $\delta\vx$ is a multiple of $(1,\ii)\T$. Since $\delta r_k=0$ is $\ee^{\ii\phi_k}$ times the difference of the multiples of the two bodies of pair $k$, the three multiples are equal, and $\vm\T\delta\vx=0$ then gives $\delta\vx=0$. Again the kernel has dimension at most 1.
\end{proof}

\begin{proof}[of Theorem~\ref{thm:criterion}(ii)]
Under the strict inequalities, the three distinct negative roots give six simple imaginary eigenvalues. Each remains isolated and simple under a small Hamiltonian perturbation. Symmetry under $\lambda\mapsto-\bar\lambda$ keeps it imaginary, giving strong and hence linear stability.

Conversely, linear stability implies spectral stability. If $c_0=0$ then all stiffnesses are nonzero: for $\kappa_k$ the only zero, $c_0=4\sigma_k\kappa_{k+1}\kappa_{k+2}/\mu^2\ne0$. The reduced zero block, of size at least two, then excludes boundedness. Lemma~\ref{lem:jordan} likewise excludes multiple negative roots. Three distinct negative roots give strict positivity of the discriminant and all coefficients.

On the nonnegative boundary, (i) gives a zero or a repeated negative root. Its block produces unbounded motion on the quotient. At a zero root, the full zero block is larger by two than the reduced one.
\end{proof}

Two vanishing stiffnesses, excluded from Theorem~\ref{thm:criterion}(ii), are treated directly. With only one nonzero stiffness, $\kappa_k$, the cubic becomes $P_3=z(z+4)(z+4-\mu_k\kappa_k/\mu)$. The three-dimensional kernel in $\sT^{[\perp]}$ has $\vw_k\T\delta\vx=0$ and $\dd\Lc=2\omega\vx_*\T\mM\delta\vx$ (Lemma~\ref{lem:split}). Since $\vx_*$ is noncollinear, it is not proportional to $\mM^{-1}\vw_k$, supported on one edge. Thus some zero eigenvector pairs nontrivially with $\vxi_{\rm rot}$. Their symplectic plane splits off, leaving one reduced zero eigenvector for algebraic multiplicity at least two. The reduced zero eigenvalue is therefore defective, as noted after Theorem~\ref{thm:criterion}.

\begin{proof}[of Corollary~\ref{cor:restricted}]
(i) At $m_3=0$, $\mu=m_1+m_2$, $(\mu_1,\mu_2,\mu_3)=(m_2,m_1,\mu)$, and only $\sigma_3=\mu^2\mh_1\mh_2\sin^2A_3$ survives. Substituting $2\bar\kappa=\kappa_{\rm p}+\kappa_3$, $E_m=\kappa_3\kappa_{\rm p}$, $E_\sigma=Q_{\rm p}$ and $E_W=\kappa_3Q_{\rm p}$ into Eq.~(\ref{eq:P3form}) gives $P_3=(z+4-\kappa_3)[z(z+4-\kappa_{\rm p})+Q_{\rm p}]=(z+4-\kappa_3)P_2(z)$.

(ii) Let $\psis=\omega^2/(m_1+m_2)$. Since $\vx_3=\mh_1(\vx_3-\vx_1)+\mh_2(\vx_3-\vx_2)$, the gradient $\nabla U_{\rm p}(\vx_3)$ is $m_1[\psis-\psi_2(|\vx_3-\vx_1|)]\,(\vx_3-\vx_1)+m_2[\psis-\psi_1(|\vx_3-\vx_2|)]\,(\vx_3-\vx_2)$. Off the line of the primaries the two directions are independent, so equilibrium holds exactly when both brackets vanish. Let $\vu_1$ and $\vu_2$ be unit vectors along the sides that join $\vx_{3*}$ to bodies 2 and 1. By Lemma~\ref{lem:hessian}, $\Hess U_{\rm p}(\vx_{3*})=\omega^2\mK_{\rm p}$ with $\mK_{\rm p}=\mh_2\kappa_1\,\vu_1\vu_1\T+\mh_1\kappa_2\,\vu_2\vu_2\T$, whose trace is $\kappa_{\rm p}$ and whose determinant is $\mh_1\mh_2\kappa_1\kappa_2\,(\det[\vu_1\ \vu_2])^2=Q_{\rm p}$.

A mode $\delta\vx_3\,\ee^{\lambda t}$ of the linearized equation $\delta\ddot\vx_3-2\omega\mj\delta\dot\vx_3=\omega^2\mK_{\rm p}\delta\vx_3$ requires $\mL_{\rm p}(\lambda)\,\delta\vx_3=0$ with $\mL_{\rm p}(\lambda)=\lambda^2\mI-2\omega\lambda\,\mj-\omega^2\mK_{\rm p}$, and $\det\mL_{\rm p}(\lambda)=\lambda^4+\omega^2(4-\tr\mK_{\rm p})\,\lambda^2+\omega^4\det\mK_{\rm p}=\omega^4P_2(\lambda^2/\omega^2)$.

(iii) The eigenvalues are $\lambda=\pm\omega\sqrt z$ with $z$ a root of $P_2$, which gives Eq.~(\ref{eq:restrictedcrit}), and strict inequalities give four simple imaginary eigenvalues. The geometric multiplicity of $\lambda$ is $\dim\ker\mL_{\rm p}(\lambda)$. For $\lambda\ne0$ the antisymmetric part $-2\omega\lambda\,\mj$ is nonzero, so this two-dimensional matrix has nullity at most one. A double root $z_0<0$ therefore gives a Jordan block and linear growth in time. If $Q_{\rm p}=0$, the eigenvalue $0$ is at least double and $\dim\ker\mK_{\rm p}=1$, again a Jordan block, unless $\kappa_1=\kappa_2=0$. In that case $\mK_{\rm p}=0$, and the solutions of $\delta\ddot\vx_3=2\omega\mj\delta\dot\vx_3$ are bounded.

(iv) At resonance both factors of Eq.~(\ref{eq:P3limit}) vanish at $z_{\rm r}$, so $P_3(z,0)=(z-z_{\rm r})^2(z-z_{\rm n})$. A displacement of $z$ from $z_{\rm r}$ thus changes the limiting cubic only to second order. To compare this change with the effect of a small third mass, we evaluate $p=\partial_\varepsilon P_3(z_{\rm r},0)$ at fixed primary masses, angles, and stiffnesses. Write
\begin{equation*}
 \Delta_1=\mh_2(\kappa_3-\kappa_1),\qquad
 \Delta_2=\mh_1(\kappa_3-\kappa_2).
\end{equation*}
Since $z_{\rm r}=\kappa_3-4$, the sum and product of the roots of Eq.~(\ref{eq:P2}) give
\begin{equation*}
 \Delta_1+\Delta_2=\kappa_3-\kappa_{\rm p}=-z_{\rm n}>0,\qquad
 z_{\rm r}z_{\rm n}=\mh_1\mh_2\,\kappa_1\kappa_2\sin^2A_3 .
\end{equation*}
Evaluating Eq.~(\ref{eq:P3form}) at $z_{\rm r}$ gives
\begin{equation*}
 P_3(z_{\rm r},\varepsilon)
 =z_{\rm r}(\kappa_3^2-2\bar\kappa\kappa_3+E_m)+\kappa_3 E_\sigma-E_W .
\end{equation*}
Multiplying the expression in parentheses by $\mu$ leaves $m_3(\kappa_3-\kappa_1)(\kappa_3-\kappa_2)$. The term in $\sigma_3$ cancels in $\kappa_3 E_\sigma-E_W$. Thus Eqs.~(\ref{eq:kbar})--(\ref{eq:Eb}) give
\begin{equation*}
 \begin{aligned}
 P_3(z_{\rm r},\varepsilon)
 ={}&\frac{\varepsilon\,z_{\rm r}\Delta_1\Delta_2}{(1+\varepsilon)\,\mh_1\mh_2}\\
 &+\frac{\varepsilon\,\kappa_3\,(\kappa_2\Delta_1\sin^2A_1+\kappa_1\Delta_2\sin^2A_2)}
 {(1+\varepsilon)^2}.
 \end{aligned}
\end{equation*}
It follows that
\begin{equation}\label{eq:resmass}
 p=\frac{z_{\rm r}\Delta_1\Delta_2}{\mh_1\mh_2}+\kappa_3\,(\kappa_2\Delta_1\sin^2A_1+\kappa_1\Delta_2\sin^2A_2).
\end{equation}
The inequality $\Delta_1+\Delta_2>0$ does not fix the signs of $\Delta_1$ and $\Delta_2$ separately. To determine the sign of $p$, we therefore write it as a sum of squares. In the term in $\sin^2A_1$ we substitute $\kappa_3=\kappa_1+\Delta_1/\mh_2$, and in the term in $\sin^2A_2$ we substitute $\kappa_3=\kappa_2+\Delta_2/\mh_1$. Using the product of the roots gives
\begin{equation*}
 \begin{aligned}
 p={}&\frac{\kappa_2}{\mh_2}\,\Delta_1^2\sin^2A_1+\frac{\kappa_1}{\mh_1}\,\Delta_2^2\sin^2A_2\\
 &+\frac{\kappa_1\kappa_2}{|z_{\rm n}|}
 \big[(\Delta_1+\Delta_2)(\Delta_1\sin^2A_1+\Delta_2\sin^2A_2)\\
 &\qquad\quad-\Delta_1\Delta_2\sin^2A_3\big].
 \end{aligned}
\end{equation*}
The sine and cosine laws give $\sin^2A_3=\sin^2A_1+\sin^2A_2-2\sin A_1\sin A_2\cos A_3$. The bracket is therefore
\begin{equation*}
 (\Delta_1\sin A_1+\Delta_2\sin A_2\cos A_3)^2+(\Delta_2\sin A_2\sin A_3)^2 .
\end{equation*}
Noncollinearity gives $\sin A_1,\sin A_2>0$, and $\Delta_1+\Delta_2>0$ excludes $\Delta_1=\Delta_2=0$. The first two terms in $p$ therefore have a strictly positive sum, and the last is nonnegative. Hence $p>0$.

The change in $P_3$ due to the third mass is therefore of first order in $\varepsilon$, whereas the change due to a displacement from the double root is of second order in $z-z_{\rm r}$. To balance the two, set $z=z_{\rm r}+\sqrt{\varepsilon}\,w$. The quotient $P_3(z_{\rm r}+\sqrt{\varepsilon}\,w,\varepsilon)/\varepsilon$ extends analytically in $\sqrt{\varepsilon}$ to $\varepsilon=0$, where it equals $(z_{\rm r}-z_{\rm n})\,w^2+p$. Since $z_{\rm r}\ne z_{\rm n}$ and $p>0$, its two roots in $w$ are simple. The implicit function theorem gives two branches near $z_{\rm r}$, while the third root is $z_{\rm n}+O(\varepsilon)$. Taking the product of the squared root differences then gives the first derivative of $D(\varepsilon)=\Disc(P_3(\cdot,\varepsilon))$. We obtain
\begin{equation}\label{eq:ressplit}
 \begin{aligned}
 z_\pm&=z_{\rm r}\pm\sqrt{\frac{-p\,\varepsilon}{z_{\rm r}-z_{\rm n}}}+O(\varepsilon),\\
 D'(0)&=-4(z_{\rm r}-z_{\rm n})^3p .
 \end{aligned}
\end{equation}
At the slow resonance, $z_{\rm r}>z_{\rm n}$ and hence $D'(0)<0$. For all sufficiently small $\varepsilon>0$ the two roots near $z_{\rm r}$ are then nonreal, so the triangle is spectrally unstable. At the fast resonance, $z_{\rm r}<z_{\rm n}$ and $D'(0)>0$. The three roots are then real and distinct for all sufficiently small $\varepsilon>0$. They remain negative by continuity, so Theorem~\ref{thm:criterion} gives linear and strong stability.
\end{proof}

In Sect.~\ref{sec:resonance} the binary separation is held fixed as $m_3$ increases. Holding the angular momentum at its limiting value instead requires a small change in the separation. For fixed $C_2$, the angular momentum at $m_3=0$, $m_1m_2\sqrt{r_3+3C_2/r_3}$, has positive derivative at $r_3=1$ since $3C_2<1$. The sides and $\Lc$ vary smoothly with $r_3$ and $m_3$, so the implicit function theorem gives $r_3=1+O(m_3)$ at fixed $\Lc$, and the angles and stiffnesses change by terms of order $m_3$. More generally, let $\Theta$ denote the primary mass fractions, angles, and stiffnesses, let $\Theta_0$ be their values at resonance, and write $D(\varepsilon,\Theta)$ for the discriminant to show this dependence. The same sign test holds if $\Theta-\Theta_0=O(\varepsilon)$. Indeed, at fixed $\Theta$, part (i) gives
\begin{equation*}
 D(0,\Theta)=\Disc(P_2)\,[P_2(\kappa_3-4)]^2 .
\end{equation*}
At $\Theta_0$ the squared factor vanishes. A change of order $\varepsilon$ in $\Theta$ therefore contributes only $O(\varepsilon^2)$ to $D(0,\Theta)$. Expanding in $\varepsilon$ at fixed $\Theta$ and using the smooth dependence of $\partial_\varepsilon D(0,\Theta)$ on $\Theta$, we obtain $D(\varepsilon,\Theta)=\varepsilon\,\partial_\varepsilon D(0,\Theta_0)+O(\varepsilon^2)$. The coefficient of $\varepsilon$ is thus the one in Eq.~(\ref{eq:ressplit}). Mere convergence of $\Theta$ to $\Theta_0$ need not suffice at the slow resonance, since the positive contribution from the squared factor can then dominate the negative term of order $\varepsilon$.

\section{Energy index and Krein signatures}\label{app:krein}

In this appendix we prove Proposition~\ref{prop:energy} and determine which of the three internal oscillations carries negative energy when the triangle is a saddle of the reduced energy. The energy of a change of shape is defined after fixing the center of mass and the angular momentum, and after removing the freedom to rotate the triangle. For $c_0\ne0$ the three invariant subspaces $\sT$, $\sR$, and $\sV$ of Lemma~\ref{lem:split} are symplectically orthogonal. Fixing the center of mass and its momentum removes $\sT$, and the condition $\dd\Lc(\vxi)=-[\vxi,\vxi_{\rm rot}]=0$ leaves $\sK=\R\vxi_{\rm rot}\oplus\sV$. Once rotations are removed, $\mS|_\sV$ governs the linear motion and $\Hess H|_\sV$ gives its quadratic energy form.

For a linearly stable triangle with all $\kappa_k\ne0$, we order the frequencies in units of $\omega$ as $\Omega_1<\Omega_2<\Omega_3$. Each $\ii\omega\Omega_s$ is a simple eigenvalue with eigenvector $\vxi_s\in\sV\otimes\C$. Our convention for the \emph{Krein signature} is $\varsigma_s=\sgn(\vxi_s^*\Hess H\,\vxi_s)$, with $*$ denoting conjugate transpose. It is the sign of the energy of the oscillation at that frequency. Indeed, $\vxi_s\T\Hess H\,\vxi_s=\ii\omega\Omega_s[\vxi_s,\vxi_s]=0$, so the real mode $\mathrm{Re}(\vxi_s\ee^{\ii\omega\Omega_st})$ has quadratic energy $\vxi_s^*\Hess H\,\vxi_s/4$, whose sign does not depend on the normalization of $\vxi_s$. In the oscillator coordinates of \citet[][Lemma~2.3.3]{MeyerOffin17}, $\varsigma_s$ is the sign of the quadratic Hamiltonian.

\begin{figure*}
\centering
\includegraphics[width=0.9\hsize]{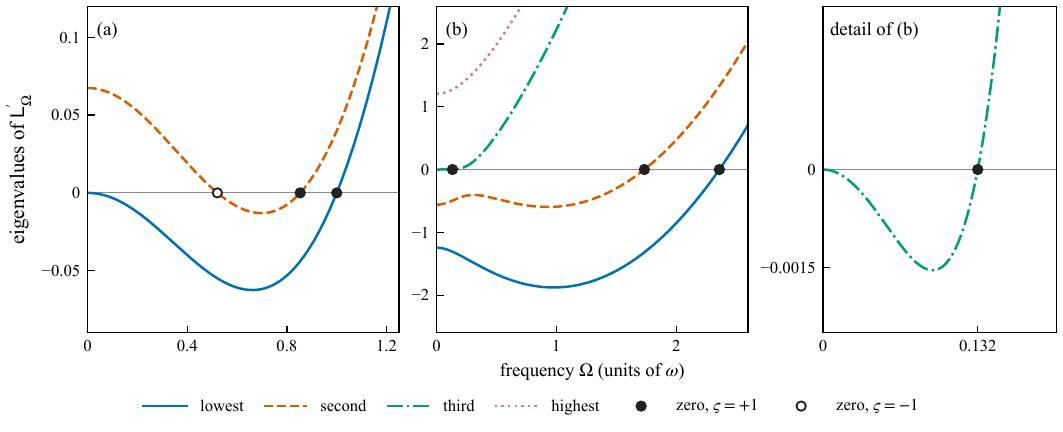}
\caption{Eigenvalues of the Hermitian matrix $\mL'_\Omega$ on $\sZ^\perp$ as functions of the frequency $\Omega$ in units of $\omega$. The line styles identify the four eigenvalues in ascending order. Circles mark the frequencies $\sqrt{-z_s}$ calculated from the cubic. Filled and open circles indicate positive and negative energies, respectively, calculated from the eigenvectors of $\mS$. At a filled circle the vanishing eigenvalue crosses zero upward, and at the open circle downward, as in Eq.~(\ref{eq:modeenergy}). Left, panel (a): a Newtonian equilateral triangle with masses $(0.97,0.02,0.01)$, with signatures $(-,+,+)$. The two highest eigenvalues start at 2.93 and 3, above the plotted range. Center, panel (b): the Lennard-Jones isosceles triangle $\mathrm{I}_1$ (Appendix~\ref{app:lj}) with masses $(0.1,0.45,0.45)$ and $\psis=0.99\,\psi_{\max}$, giving stiffnesses $(1.36,-1.66,-1.66)$ and signatures $(+,+,+)$. Right: enlargement of the first positive zero crossing of the third eigenvalue in (b). The vertical ranges of the three panels differ.}
\label{fig:krein}
\end{figure*}

\begin{proposition}[index and Krein signatures]\label{prop:krein}
Let $\vx_*$ be a noncollinear relative equilibrium with $\kappa_k\ne0$ for $k=1,2,3$ and $c_0\ne0$, and let $n_+$ and $n_-$ be the numbers of positive and of negative stiffnesses.

(a) The restriction of $\Hess H$ to $\sV$ is nondegenerate and has $\ind=n_+-[\,c_0\kappa_1\kappa_2\kappa_3>0\,]$ negative eigenvalues, as in Eq.~(\ref{eq:index}).

(b) For a linearly stable equilibrium $c_0>0$, and the signatures and index are as follows. For $n_+\le1$ they are $(+,+,+)$ and $\ind=0$. For $n_+\ge2$ they are $(-,+,+)$ or $(+,-,+)$ and $\ind=2$.

(c) Let a family of relative equilibria be given by masses, angles, and stiffnesses that are continuous functions of a parameter on a closed interval, with $\kappa_k\ne0$ and $c_0\ne0$ throughout, and let it be linearly stable except at the upper endpoint. If two or three frequencies have the same limit at that endpoint, then before it any two of them that are adjacent in the order $\Omega_1<\Omega_2<\Omega_3$ have opposite signatures, and the equilibrium at the endpoint is not linearly stable. Hence $(+,+,+)$ allows no collision and $(-,+,+)$ only $\Omega_1=\Omega_2$, whereas $(+,-,+)$ excludes none, the triple one included. Every collision involves the mode of negative energy.
\end{proposition}

\begin{proof}
(a) Let $\vp=\delta\vy+\omega\mM\mJ\,\delta\vx$. Completing the square in $H$ and using $\Hess U=\omega^2\mM\mC$ gives
\begin{equation}\label{eq:square}
\vxi\T\Hess H\,\vxi=\vp\T\mM^{-1}\vp-\omega^2\,\delta\vx\T\mM(\mI+\mC)\,\delta\vx,
\end{equation}
where $\mM(\mI+\mC)=\mu^{-1}(\vm\vm\T+\mW\mLam\mW\T)$ by Eq.~(\ref{eq:Cstruct}). The five columns of $[\vm\ \mW]$ are independent by $\vone\T\mW=0$, $\vone\T\vm=\mu\mI_2$ and Lemma~\ref{lem:C}. Sylvester's law gives $\mM(\mI+\mC)$ inertia $(2+n_+,n_-,1)$ in the order positive, negative, zero. The square in Eq.~(\ref{eq:square}) adds six positive directions, hence $\Hess H$ has inertia $(6+n_-,2+n_+,1)$ and kernel $\R\vxi_{\rm rot}$.

To count the negative directions that survive reduction, we subtract the contributions of $\sT$ and $\sR$. The invariant summands are orthogonal for $\Hess H$ since $\vxi\T\Hess H\,\vzeta=[\vxi,\mS\vzeta]$. On $\sT$ the form is $\mu|\va_2|^2+2\omega\mu\va_2\T\mj\va_1$ of inertia $(2,2,0)$. On $\sR$ the rotation spans the kernel, and along the family tangent $\vxi_\omega$ of Appendix~\ref{app:linear} the value is $\vxi_\omega\T\Hess H\,\vxi_\omega=\dd\Lc/\dd\omega$. By Eq.~(\ref{eq:c0L}), $\dd\Lc/\dd\omega=-(\Lc/\omega)\mu^2c_0/(\kappa_1\kappa_2\kappa_3 W)\ne0$. Subtracting the inertias on $\sT$ and $\sR$ leaves no zero and $n_+-[\,\dd\Lc/\dd\omega<0\,]$ negative eigenvalues on $\sV$, giving (a).

(b) For a linearly stable triangle, $c_0>0$ and the roots $z_s=-\Omega_s^2$ are distinct and negative (Theorem~\ref{thm:criterion}). Part (a) gives the index. To find which frequency carries negative energy, we follow the eigenvalues in Fig.~\ref{fig:krein} through zero. On $\sZ^\perp$ the pencil $\mL(\ii\Omega)$ equals $\mL'_\Omega=\mK_0+\Omega^2\mI+2\ii\Omega\mJ$. It is self-adjoint for the positive inner product $\delta\vx^*\mM\delta\vx'$, since $\mM\mC$ is symmetric and $\mM\mJ$ antisymmetric. Its four ordered eigenvalues are real and locally Lipschitz in $\Omega$ by the Hermitian eigenvalue perturbation bound and smoothness of the pencil. Their product is $-\Omega^2P_3(-\Omega^2)$ by Appendix~\ref{app:cubic}. Let $N(\Omega)$ count those below zero.

For large $\Omega$ the $\Omega^2\mI$ term dominates and $N=0$. At zero, $\mK_0|_{\sZ^\perp}$ has inertia $(n_+,n_-,1)$ by Eq.~(\ref{eq:Cstruct}) and Lemma~\ref{lem:C}, with rotation eigenvector $\mJ\vx_*$. Dividing the product $-\Omega^2P_3(-\Omega^2)$ by the three eigenvalues that remain nonzero shows that the branch issuing from zero equals $-c_0\,\Omega^2[1+o(1)]$ divided by the product of the nonzero eigenvalues of $\mK_0|_{\sZ^\perp}$, whose sign is $(-1)^{n_-}$. As $c_0>0$, $N(0^+)=n_-+[n_-\ \mathrm{even}]$. Figure~\ref{fig:krein}(a) illustrates $N(0^+)=1$ for $n_+\ge2$, and panel (b) illustrates $N(0^+)=3$ for $n_+\le1$.

Each $\Omega_s$ is a simple zero of the product. Local Lipschitz continuity excludes two vanishing eigenvalues there. The unique vanishing eigenvalue $\Lambda$ is simple, differentiable and has $\Lambda'(\Omega_s)\ne0$. For its eigenvector $\delta\vx$ at $\Omega_s$, differentiating the eigenvalue equation gives $\Lambda'(\Omega_s)\,\delta\vx^*\mM\delta\vx=2\delta\vx^*\mM(\Omega_s\mI+\ii\mJ)\delta\vx$. The corresponding $\mS$-eigenvector has $\delta\vy=\omega\mM(\ii\Omega_s\mI-\mJ)\delta\vx$. Its momenta sum to zero, and its bracket with $\sR$ vanishes since its eigenvalue is nonzero. Thus $\vxi_s\in\sV\otimes\C$. Substituting $\vp=\ii\omega\Omega_s\mM\delta\vx$ in the Hermitian form of Eq.~(\ref{eq:square}) and using $\mC\delta\vx=-(1+\Omega_s^2)\delta\vx-2\ii\Omega_s\mJ\delta\vx$ gives
\begin{equation}\label{eq:modeenergy}
\vxi_s^*\Hess H\,\vxi_s=\omega^2\,\Omega_s\,(\delta\vx^*\mM\,\delta\vx)\,\Lambda'(\Omega_s).
\end{equation}
An upward crossing therefore has positive energy and lowers $N$ by one. A downward crossing has negative energy and raises $N$ by one. Since $N=0$ above $\Omega_3$, the signatures sum to $N(0^+)$. A sum of three requires all positive signs. A sum of one requires one negative sign, which cannot be last since $N\ge0$ between $\Omega_2$ and $\Omega_3$.

(c) Choose coordinates with one side direction fixed and a fixed orientation. In a continuous mass-orthonormal basis of $\sZ^\perp$, the normalized pencil varies continuously with the parameter by Eq.~(\ref{eq:Cstruct}). At simple crossings the slope sign is locally constant by Eq.~(\ref{eq:modeenergy}). At a collision $\Omega_0>0$ since $c_0\ne0$. Lemma~\ref{lem:jordan} gives only one eigenvector, so $\mL'_{\Omega_0}$ has a simple zero eigenvalue. Nearby there is just one eigenvalue branch close to zero. It is continuous in $\Omega$ and the parameter jointly, and differentiable in $\Omega$. Before the endpoint the colliding frequencies are consecutive simple zeros of this real branch, hence their slopes alternate. At the endpoint the multiple root gives a Jordan block. This excludes both an upper-pair and a triple collision for $(-,+,+)$.
\end{proof}

Both patterns that Proposition~\ref{prop:krein}(b) allows for $n_+\ge2$ occur. The negative-energy mode lies at the lowest frequency in Fig.~\ref{fig:krein}(a). It lies at the middle frequency, giving $(+,-,+)$, for the following parameters, which we found by a numerical search among linearly stable triangles with three positive stiffnesses,
\begin{equation*}
\begin{aligned}
(m_1,m_2,m_3)&=(0.023145,\,1,\,0.004617),\\
(r_1,r_2,r_3)&=(0.889338,\,2.351757,\,2.051473),\\
(\kappa_1,\kappa_2,\kappa_3)&=(2.581535,\,4.813455,\,4.068739).
\end{aligned}
\end{equation*}

\begin{proof}[of Proposition~\ref{prop:energy}]
Parts (i) and (iii) follow from Proposition~\ref{prop:krein}(a,b). For (ii), $c_0<0$ gives $P_3$ a positive root. For $c_0>0$ and $n_+\le1$, Eq.~(\ref{eq:index}) gives $\ind=0$ since the stiffness product is positive exactly for $n_+=1$. The conserved quadratic form on $\sV$ is then positive definite, giving bounded linear solutions and the strict test of Theorem~\ref{thm:criterion}.

The same positive form controls the nonlinear motion at fixed angular momentum. In the centered symplectic space the compact rotation group acts freely near the triangle, preserves $H$, and has momentum map $\Lc$. The space $\sV$ complements the orbit tangent in $\ker\dd\Lc$. Positive definiteness on this complement gives nonlinear stability modulo rotations by the energy-momentum criterion in \citet[][Definition~2.3 and Theorem~2.5]{Schmah06} (see also \citealt{SLM,Patrick}). Finally $c_0=\mu^{-2}\sum_k\sigma_k\kappa_{k+1}\kappa_{k+2}(4-\kappa_k)$ is positive term by term when all stiffnesses are negative.
\end{proof}

\section{Isosceles coefficients and existence}\label{app:closed}

This appendix collects two results used in Sect.~\ref{sec:applications} and in Appendices~\ref{app:lj} and~\ref{app:prolate}. For the first, take an isosceles triangle whose base joins two equal masses, $m_2=m_3$. Let $\chi$ be the ratio of base length to leg length, so $0<\chi<2$. If the two legs have the same stiffness $\kappa_{\rm s}$ and the base has stiffness $\kappa_{\rm b}$, the geometry enters the cubic through $\sin^2 A_1=\chi^2(4-\chi^2)/4$ and $\sin^2 A_2=\sin^2 A_3=(4-\chi^2)/4$. With $\bar\kappa=[m_2\kappa_{\rm b}+(m_1+m_2)\kappa_{\rm s}]/\mu$ from Eq.~(\ref{eq:kbar}), we obtain from Eq.~(\ref{eq:c0})
\begin{align*}
 c_2&=8-2\bar\kappa,\\
 c_1&=16-8\bar\kappa+(m_1\kappa_{\rm s}^2+2m_2\kappa_{\rm s}\kappa_{\rm b})/\mu\\
 &\quad+\frac{m_2(4-\chi^2)}{4\mu^2}\,\kappa_{\rm s}(m_2\chi^2\kappa_{\rm s}+2m_1\kappa_{\rm b}),\\
 c_0&=\frac{m_2(4-\chi^2)}{4\mu^2}\,\kappa_{\rm s}\big[m_2\chi^2\kappa_{\rm s}(4-\kappa_{\rm b})\\
 &\qquad\qquad+2m_1\kappa_{\rm b}(4-\kappa_{\rm s})\big].
\end{align*}
For $\kappa_{\rm s}\ne0$, the reduced system has a zero eigenvalue exactly when the bracket in $c_0$ vanishes. Along a family of triangles, a zero of the bracket identifies a possible crossing. Whether the root changes sign must be checked separately.

The oblate law of Sect.~\ref{sec:oblate} and the two-term law of Appendix~\ref{sec:manev} require that the three equilibrium distances form a triangle. For two attractive powers this follows from the weak triangle inequalities on the coefficients.

\begin{lemma}[existence for nonnegative pair coefficients]\label{lem:existence}
Let $g_k=r^{-a}+\beta_k r^{-b}$, with $0<a<b$ and $\beta_k\ge0$. If $\beta_k\le\beta_{k+1}+\beta_{k+2}$ for each $k$, every $\psis>0$ selects unique side lengths that satisfy all strict triangle inequalities.
\end{lemma}
\begin{proof}
For a given $\psis$ solve the side equation for the coefficient, $\beta_k=B(r_k)$ with $B(r)=(\psis r^{b+2}-ar^{b-a})/b$. The smallest admissible side is $r_{\rm N}=(a/\psis)^{1/(a+2)}>0$, attained when $\beta_k=0$. For $r\ge r_{\rm N}$, $\psis r^{a+2}\ge a$ and $(b+2)(b+1)>(b-a)(b-a-1)$, so differentiation gives $B'>0$ and $B''>0$. Its inverse $B^{-1}$ on $[0,\infty)$ is therefore increasing and concave, with $B^{-1}(0)=r_{\rm N}$. The increment of $B^{-1}$ over an interval of given length decreases as the interval moves to the right: $B^{-1}(\beta+\beta')-B^{-1}(\beta')\le B^{-1}(\beta)-B^{-1}(0)$ for $\beta,\beta'\ge0$. Applying this bound to the coefficient inequality gives $r_k\le B^{-1}(\beta_{k+1}+\beta_{k+2})\le r_{k+1}+r_{k+2}-r_{\rm N}$. The positive intercept $r_{\rm N}$ makes the side inequality strict even when the coefficient inequality is an equality.
\end{proof}

\section{Single-hump forces and the Lennard-Jones example}\label{app:lj}
For the forces of Sect.~\ref{sec:nonmonotone}, whose $\psi$ has a single maximum, each side can take either of two lengths. For the Lennard-Jones law, \citet{CLP} classified the resulting central configurations of three equal masses and determined their spectral stability, in part numerically.

\begin{lemma}[branches of a single-hump force]\label{lem:hump}
Suppose all pairs share a smooth $\psi$ which is nonpositive up to its zero $d_0$, increases strictly with $\psi'>0$ on $(d_0,d_{\max})$ and has $\psi'<0$ on $(d_{\max},\infty)$. Assume $\psi''(d_{\max})<0$ and $\psi\to0$ at infinity. For $0<\psis<\psi_{\max}=\psi(d_{\max})$, let $d_1<d_2$ solve $\psi(d)=\psis$. Each root gives an equilateral branch $\mathrm E_i$ of side $d_i$. The isosceles branch $\mathrm I_i$ has legs $d_i$ and the other root as its base. The long-leg branch $\mathrm I_2$ always exists, whereas $\mathrm I_1$ requires $d_2<2d_1$. At the maximum only the equilateral triangle of side $d_{\max}$ remains. Above it no triangle exists.
\end{lemma}
\begin{proof}
Equation~(\ref{eq:cc}) allows either root on each side. There are two equilateral choices and at most three labeled choices of apex for each isosceles shape. Two long legs always span the short base. Two short legs span the long base only if $2d_1>d_2$.
\end{proof}
On $\mathrm I_1$, $\psi$ decreases along the base and increases along the legs, so $\kappa_{\rm b}>0$ and $\kappa_{\rm s}<0$. With body 1 at the apex, Eqs.~(\ref{eq:c0L}) and~(\ref{eq:index}) give a nondegenerate reduced-energy minimum precisely when $4\rho_1/\kappa_{\rm b}+4(1-\rho_1)/\kappa_{\rm s}>1$. This is also the condition for linear stability on $\mathrm I_1$. On $\mathrm I_2$ the signs are exchanged and two stiffnesses are positive. A linearly stable $\mathrm I_2$ therefore has index two.

\begin{lemma}[stability near the fold]\label{lem:fold}
Under Lemma~\ref{lem:hump}, fix positive masses with body 1 at the apex and put $\psis=(1-y)\psi_{\max}$. For sufficiently small $y>0$, both isosceles types are linearly stable if $m_1(m_2+m_3)<m_2m_3$, and spectrally unstable if the inequality reverses.
\end{lemma}
\begin{proof}
Near the maximum the two distances are $d_{\max}\mp[2y\,\psi_{\max}/|\psi''(d_{\max})|]^{1/2}+O(y)$. Set $\kappa_{\rm f}=d_{\max}[2y\,|\psi''(d_{\max})|/\psi_{\max}]^{1/2}>0$. Listing the base first, the stiffnesses are $\pm\kappa_{\rm f}(1,-1,-1)+O(\kappa_{\rm f}^2)$. Equation~(\ref{eq:c0}) gives $c_0=3\kappa_{\rm f}^2[m_2m_3-m_1(m_2+m_3)]/\mu^2+O(\kappa_{\rm f}^3)$. One root approaches zero as $-c_0(1+O(\kappa_{\rm f}))/16$. For the other two, the cubic reduces at leading order to a quadratic in $(z+4)/\kappa_{\rm f}$, whose roots give a separation in $z$ of $2\kappa_{\rm f}(m_2+m_3)/\mu$ to first order. Both roots remain real, distinct and negative. The sign of the root near zero therefore decides stability.
\end{proof}

\begin{figure}
\centering\includegraphics[width=0.93\hsize]{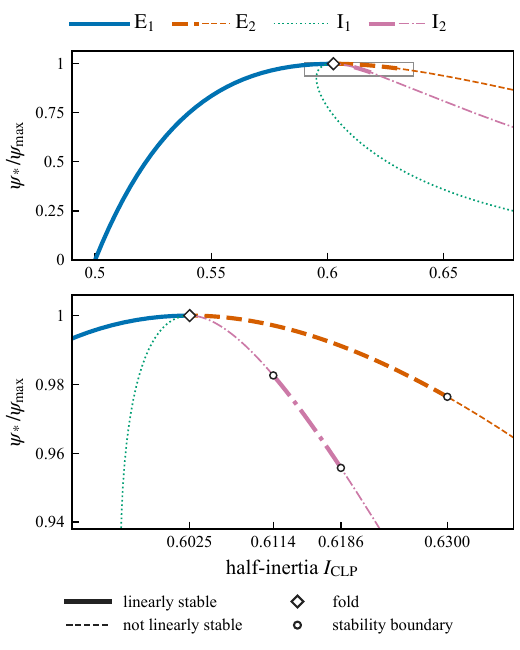}
\caption{Relative equilibria of three unit masses under the Lennard-Jones law, in the plane of half-inertia $I_{\rm CLP}$ \citep{CLP} and force ratio $\psis/\psi_{\max}$. Top: the four branches given by the two solutions $d_1<d_2$ of $\psi(d)=\psis$: equilateral with short ($\mathrm E_1$) or long ($\mathrm E_2$) sides, and isosceles with short ($\mathrm I_1$) or long ($\mathrm I_2$) legs. Thick segments satisfy the four strict inequalities of Theorem~\ref{thm:criterion} and are linearly stable. Thin segments fail at least one. Bottom: enlargement of the boxed region. The diamond marks the fold at $\psis=\psi_{\max}$, where the four branches meet. The circles mark the ends of the stable segments: $c_0=0$ and $\Disc(P_3)=0$ on $\mathrm I_2$, and $\kappa=2$ on $\mathrm E_2$.}
\label{fig:lj}
\end{figure}

For the repulsive two-term laws $g=r^{-1}-r^{-b}$ of Sect.~\ref{sec:nonmonotone} with equal masses, the isosceles family with two short legs is linearly stable between the collinear limit and its first zero of $c_0$. In units of $\psis/\psi_{\max}$, the endpoints of this open interval are approximately $(0.51392,0.68713)$ for $b=2$ and $(0.44686,0.47854)$ for $b=3$. To test the full branches, we eliminated the length scale using $\psi(d_1)=\psi(d_2)$ and expressed the coefficients from Appendix~\ref{app:closed} in terms of $x=d_1/d_2$. A Sturm count gives one interior zero of the numerator of $c_0(x)$ on each short-leg branch ($1/2<x<1$). On both long-leg branches ($0<x<1$), $c_0<0$ throughout. For equal masses interacting through a Lennard-Jones potential, linear stability occurs on the long-leg branch instead (Fig.~\ref{fig:lj}). Which isosceles branch is stable is thus a property of the particular law and not of forces with two equilibrium distances in general.

Figure~\ref{fig:lj} follows these branches for the Lennard-Jones force function $g=2r^{-6}-r^{-12}$, with pair energy $m_i m_j(r^{-12}-2r^{-6})$. For three unit masses, the half-inertia of \citet[][Eq.~32]{CLP} is $I_{\rm CLP}=I/2=\sum_k r_k^2/6$, which we use to compare with their results. On the short equilateral branch all three stiffnesses are negative and the reduced energy has a minimum. The long equilateral branch is linearly stable from the fold at $I_{\rm CLP}\simeq0.602536$ up to, but excluding, $2^{-2/3}$, where $\kappa=2$. At the fold $\kappa=0$ and the motion is linearly stable by Corollary~\ref{cor:equal}. Both ends of this interval appear in \citet{CLP}, in their Theorem~7 and in their Theorem~11(c), which gives spectral stability of the equilateral family for $1/2<I_{\rm CLP}\le2^{-2/3}$.

On the short-leg isosceles branch the same sign test gives $c_0<0$ throughout $1/2<d_1/d_2<1$, so that this branch is spectrally unstable. On the long-leg branch the interval of linear stability (thick segment of $\mathrm I_2$ in Fig.~\ref{fig:lj}, bottom) opens at $I_{\rm CLP}\simeq0.61144$ ($c_0=0$) and closes at $0.61864$ ($\Disc=0$), both endpoints excluded. In increasing order of $\psis/\psi_{\max}$ the endpoints are $0.9557$ and $0.9826$. The interval of spectral stability that \citet[][Theorem~11(e*)]{CLP} obtained numerically lies inside ours, within $2\times10^{-4}$ in half-inertia at each end.

Unequal masses can change the stability of either isosceles branch near the fold. For $(m_1,m_2,m_3)=(0.1,0.45,0.45)$ at $\psis=0.99\psi_{\max}$, the $\mathrm I_2$ roots are $-5.391$, $-2.519$ and $-0.0833$, three distinct negative values. To compare the two branches over all masses, we fix body 1 at the apex and sample uniformly in area on the mass simplex. In coordinates $q=(m_2+m_3)/\mu$ and $h=m_3/(m_2+m_3)$, the density is $2q$. Lemma~\ref{lem:fold} requires $q>[1+h(1-h)]^{-1}$ in the limit $y\to0^+$, apart from a set of zero area. The limiting stable fraction is therefore the same on both branches,
\begin{equation*}
 \int_0^1\!\left(1-\frac{1}{[1+h(1-h)]^2}\right)\dd h\simeq0.25567 .
\end{equation*}
At a finite distance from the fold, by contrast, the two branches differ. At $y=10^{-4}$ we tested two million draws per branch, using all four strict inequalities because $c_0>0$ alone suffices only on $\mathrm I_1$. The estimated stable fractions, $0.246$ for $\mathrm I_1$ and $0.266$ for $\mathrm I_2$, differ from the common limit by much more than their sampling standard errors of about $3\times10^{-4}$.

\section{The Manev law with mass-dependent coefficients}\label{sec:manev}
\begin{figure*}
\centering\includegraphics[width=0.86\hsize]{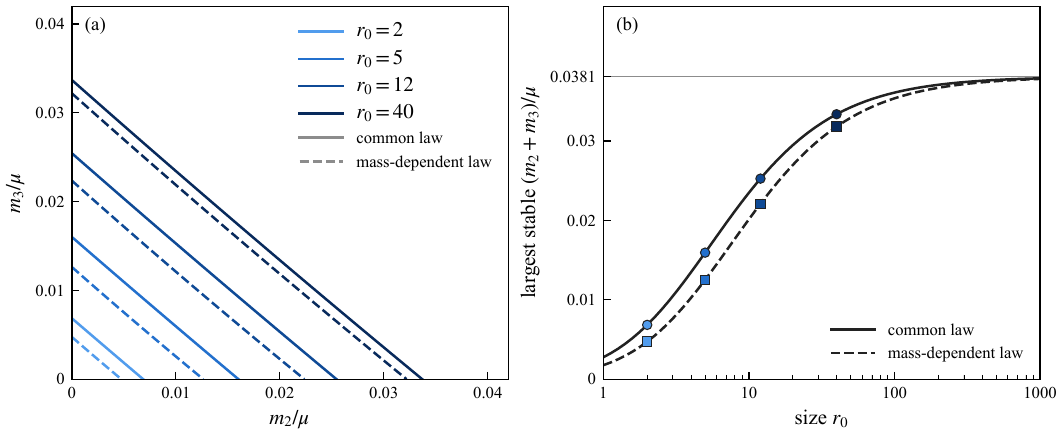}
\caption{Mass limits for linear stability under the Manev law, with a term in $r^{-2}$ added to the Newtonian one. Left: stability boundaries in the plane of the two smaller mass fractions at the rotation rates for which the equal-mass triangle has the side $r_0=2,5,12,40$ (colors, light to dark). Solid curves show the boundary from Eq.~(\ref{eq:uniformfc}) for the law common to all pairs. Dashed curves show the boundary for the mass-dependent law of Eq.~(\ref{eq:model}), a double root of the cubic located numerically along rays of fixed $m_2/m_3$. For the common law the stable triangles are those between the origin and the boundary. A scan of each ray up to $m_2+m_3=\mu/2$ found the same for the mass-dependent law. Right: critical combined mass fraction on $m_2=m_3$ versus $r_0$ on a logarithmic scale, for the common law (solid) and the mass-dependent law (dashed). Circles and squares pick out the four sizes at left. Both laws approach the horizontal Newtonian limit.}
\label{fig:manev}
\end{figure*}

This appendix compares the stability limits of the common two-term law of Sect.~\ref{sec:uniform} with those obtained when the coefficient of its second term depends on the pair, so that the sides become unequal. An example is the law of Manev in its original form, which for two bodies adds to the Newtonian potential a term in $r^{-2}$ whose coefficient, relative to the Newtonian one, is proportional to the sum of the two masses \citep{Maneff,Diacu}. We extend the two-body force to Eq.~(\ref{eq:U}) by assigning each pair a coefficient proportional to its mass sum, normalized to $\beta>0$ for three equal masses,
\begin{equation}\label{eq:model}
 g_k=r^{-1}+\beta_k r^{-2},\qquad \beta_k=\frac{3\beta\mu_k}{2\mu}.
\end{equation}
At a fixed rotation rate, the resulting side length increases with $\beta_k$ (Lemma~\ref{lem:existence}). The three coefficients obey the triangle inequalities, so the sides form a triangle. The pair opposite the heaviest body has the smallest mass sum and hence the shortest side. Three unequal masses, therefore, give a scalene equilibrium, in agreement with the shapes found by \citet{Arredondo14} for two-term laws whose coefficients depend on the masses.

Two triangles at the same rotation rate illustrate how the mass distribution changes stability. Take $\beta=1$ and identify the rotation rate by the side $r_0$ of the equal-mass triangle. At $r_0=12$, the masses $(0.98,0.015,0.005)$ give sides $(11.419,12.250,12.258)$ and three distinct negative roots $(-0.805,-0.529,-0.280)$, so the reduced motion is bounded. For $(0.90,0.07,0.03)$, the roots include $-0.412\pm0.722\ii$, giving a growing oscillation. In the stable case, all three stiffnesses are positive, and the energy has an index of two.

Figure~\ref{fig:manev} compares the critical masses for the common law of Sect.~\ref{sec:uniform} and for the mass-dependent law of Eq.~(\ref{eq:model}) at the same rotation rates. In its left panel, each pair of curves bounds, at one size $r_0$, the region near the origin in which the triangle is linearly stable, and the dashed boundary of the mass-dependent law lies inside the solid boundary of the common law. On $m_2=m_3$, shown in the right panel, the mass-dependent law gives smaller critical fractions $(m_2+m_3)/\mu$: $0.0125,0.0221,0.0318$ at $r_0=5,12,40$, respectively, compared with $0.0159,0.0253,0.0334$ for a common coupling. The same ordering holds at all the sizes plotted in the right panel. Both approach the Newtonian value $0.03813$ as $r_0$ increases. With this normalization, the scalene triangle thus tolerates less mass in its two lighter bodies than the equilateral one at the same rotation rate, at all the sizes plotted.

\section{A prolate body: energy minimum and vertical motion}\label{app:prolate}
This appendix treats a triangle with one prolate body. The one-body formulas of Sect.~\ref{sec:oblate}, $v=3C_1/r_2^2$, $r_1/r_2=(1+v)^{-1/3}$, and $\kappa_{\rm s}=(3+5v)/(1+v)$ for the two legs, extend to negative $v$, for which the quadrupole is prolate. For three finite masses, \citet{Hernandez15} use the same quadrupole coefficient $C_1$ and the same parameter $v$. Substituting our coefficients from Eq.~(\ref{eq:c0}) into the cubic of their Lemma~5.2 recovers $v_{\rm c}\simeq-0.454629$. This is the upper end of their interval $-3/5<v<v_{\rm c}$ of stability for all mass distributions (see Sect.~\ref{sec:linear} for their boundary convention).

The reduced energy distinguishes two regions in this comparison. For $-3/5<v<1$, all three stiffnesses are positive. Where $c_0>0$ the energy has index two, consistent with the inconclusive energy test on p.~224 of \citet{Hernandez15}. For $-7/8<v<-3/5$, by contrast, only the base stiffness is positive. Wherever $c_0>0$ the planar reduced energy has a minimum, giving nonlinear stability modulo rotations (Proposition~\ref{prop:energy}). For example, $(m_1,m_2,m_3)=(1,10,10)$ and $v=-19/27$ give $r_1/r_2=3/2$, $\kappa_{\rm s}=-7/4$, and $c_0=65/768>0$ (Appendix~\ref{app:closed}). This triangle is an exception to the index two that their numerical experiments indicated for a nonspherical body (their p.~238). The interval requires $|C_1|/r_2^2>1/5$, where higher multipoles may be important.

Whether that planar minimum is stable against a vertical displacement depends on the force away from the plane. For central extensions $g_{ij}(|\vq_i-\vq_j|)$, including the one used by \citet{Hernandez15}, the vertical restoring coefficient on every side equals $\psis$. After removing vertical center-of-mass motion, each displacement satisfies $\ddot{\zeta}_i=-\omega^2\zeta_i$. The relative vertical oscillations therefore preserve the planar spectral and linear criteria. For a common law on the equilateral triangle, this neutral vertical motion is part of Theorem~6.12 of \citet{Santos27}. The argument above extends it to any triangle and any central pair laws.

For a physical quadrupole with fixed axes, the three-dimensional pair term is $(C_i+C_j)(r^{-3}-3(\zeta_i-\zeta_j)^2r^{-5})$, where $r$ is the spatial separation. It gives a vertical restoring coefficient $\psis(\kappa_k-2)$ on the side $k$. With one nonspherical body, the two squared relative vertical frequencies, in units of $\omega^2$, are $\kappa_{\rm s}-2$ and $1+(\kappa_{\rm s}-3)\,m_1/\mu$. The first equals $(1+3v)/(1+v)$ and is negative for $-7/8<v<-1/3$, whatever the masses, so that a vertical perturbation grows exponentially at every planar minimum. Since $v_{\rm c}<-1/3$, the same holds on the whole interval $-3/5<v<v_{\rm c}$. Its planar stability for all mass distributions therefore carries over to three dimensions for the central extension, but not for a quadrupole with fixed axes. For an oblate body, $v>0$, both are positive.

\end{appendix}
\end{document}